\documentclass[11pt, a4paper]{article}

\usepackage{xeCJK}
\setCJKmonofont{bsmi00lp.ttf}

\usepackage{amsmath, amssymb, amsfonts} 
\usepackage{graphicx}                   
\usepackage{booktabs}                   
\usepackage{longtable}                  
\usepackage{geometry}                   
\usepackage{float}                      
\usepackage{hyperref}                   
\usepackage{enumitem}                   
\usepackage{pdflscape}                  
\usepackage[strings]{underscore}        

\usepackage[backend=biber, style=ieee, sorting=none]{biblatex}
\usepackage{authblk}

\begin{document}

\title{Comparing Identifier Naming Practices Between Chinese and American Developers}

\author{Hsin-Chun Yin \\ \href{mailto:sam.yiin.work@gmail.com}{sam.yiin.work@gmail.com}
\and Dror G. Feitelson \\ \href{mailto:feit@cs.huji.ac.il}{feit@cs.huji.ac.il}}
\affil{The Rachel and Selim Benin School of Computer Science and Engineering, The Hebrew University of Jerusalem}

\date{}

\maketitle

\begin{abstract}
Identifiers act as the narrative backbone of software, yet they are rarely analyzed as artifacts of human language. This study investigates whether the linguistic background of a developer—specifically the typological differences between English and Mandarin Chinese—systematically influences naming practices. By combining large-scale mining of GitHub repositories with a targeted cognitive survey, we compare the coding styles of developers from China and the United States. The results provide strong evidence of linguistic transfer: Chinese developers frequently omit morphological markers for plurality and past tense, mirroring the grammatical constraints of their native tongue. Additionally, we identify a distinct divergence in lexical economy, where Chinese developers demonstrate a preference for brevity and abbreviations, while American developers favor more verbose, formal descriptions. These findings suggest that source code is not a linguistically neutral medium but is instead shaped by the distinct ``dialects'' and cognitive habits of its authors.
\end{abstract}


\section{Introduction}

Identifiers—the names assigned to variables, functions, and classes—constitute the semantic fabric of source code. Comprising approximately 70\% of the text in a typical program \cite{Deissenboech-conciseAndConsistentNaming}, identifiers act as the narrative backbone of software. For developers tasked with maintenance and debugging, well-chosen identifiers are the most critical form of documentation, frequently valued over formal comments \cite{Salviulo-Comprehension, Osman-Comprehension}. The clarity of these names is a primary determinant of program comprehension and bug prevention.

However, naming is not a purely technical exercise; it is an intrinsically human act of communication, abstraction, and categorization. This remains relevant as AI tools increasingly generate and analyze source code: meaningful identifier names continue to matter to human maintainers and to tools for search, generation, review, and maintenance. As software development becomes an increasingly distributed global enterprise, codebases are authored by individuals from diverse linguistic backgrounds. This raises a fundamental yet underexplored question: \textit{how do the languages we speak shape the code we write?}

The theory of \textit{linguistic relativity} posits that the grammatical and semantic structures of a native language influence its speakers' perception and categorization of the world \cite{Lucy-LinguisticRelativityReview}. While strong determinism has been largely discarded, substantial evidence supports the view that language biases habitual patterns of thought \cite{boroditsky-LinguisticRelativity}. For instance, differences in grammatical gender or number systems have been shown to affect cognitive processing in non-linguistic tasks \cite{relativity-number}. Programming, which requires the formalization of abstract concepts, represents a fertile domain for these linguistic influences to manifest.

Despite the intuitive link between natural language and coding style, there is a distinct gap in empirical research investigating the impact of native language on identifier naming. This paper addresses that gap through a mixed-methods comparative study of two linguistically distinct groups: native Mandarin Chinese speakers and native speakers of American English. By analyzing naming choices in Python—a language selected for its proximity to natural language—we seek to uncover systematic differences in coding style driven by linguistic background.

\section{Related Work and Theoretical Background}

\subsection{The Critical Role of Identifier Naming}
Identifier naming is central to software quality. Empirical studies consistently demonstrate that developers rely on meaningful names to decode program logic \cite{Salviulo-Comprehension, Osman-Comprehension, Liu-Comprehension}. In controlled comprehension tasks, descriptive identifiers have sometimes improved function-identification accuracy or reduced comprehension time, whereas misleading or non-descriptive identifiers can impede identification of program intent \cite{Gellenbeck-Comprehension, Blinman-Comprehension, Dror-Comprehension}.

Prior research has categorized naming practices by developer experience, noting that experts tend to use longer, more descriptive identifiers \cite{Dror-HowDevChoseName, Dror-ReproducingHowDev}. However, the variable of language background remains underexplored. Initial findings suggest that non-native English speakers may select suboptimal identifiers due to limited access to nuanced semantic connotations \cite{Dror-HowDevChoseName}, but systematic comparisons of structural influence are lacking.

\subsection{Linguistic Relativity and Typological Divergence}

The theory of linguistic relativity posits that the grammatical and semantic structures of a native language influence its speakers' perception and categorization of the world \cite{boroditsky-LinguisticRelativity, Lucy-LinguisticRelativityReview}. If language indeed shapes habitual thought, it stands to reason that the act of naming in software—an exercise in abstraction and definition—may be susceptible to these linguistic biases. To investigate this connection, we utilize the World Atlas of Language Structures (WALS) to identify specific typological divergences between Mandarin and English that are likely to manifest in source code.

One significant structural difference lies in the concept of plurality. English typically requires obligatory plural marking on nouns (e.g., adding \textit{-s}) \cite{wals-34-pluralNoun}. In contrast, Mandarin nouns are generally number-neutral, with quantity inferred from context or indicated via specific classifiers rather than morphological changes. As illustrated in the table below, while English modifies the noun itself to indicate number, Mandarin modifies the pre-nominal phrase.

\begin{center}
\begin{tabular}{cc|cc}
\toprule
\multicolumn{2}{c|}{\textbf{English}} & \multicolumn{2}{c}{\textbf{Mandarin}} \\
\midrule
one & dog & 一隻 & 狗 (one classifier dog) \\
three & \textit{dogs} & 三隻 & 狗 (three classifier dog) \\
\bottomrule
\end{tabular}
\end{center}

Additional typological divergences relevant to identifier naming include Mandarin's lack of morphological tense marking and its distinct strategies for forming yes/no questions, both of which we examine in the research questions below. Together with Mandarin's number neutrality, these constraints provide specific, testable cases for analyzing how native language may unconsciously shape the structure of identifier names.

\subsection{Naming Conventions and Statistical Properties}
Beyond semantic content, the structural form of identifiers has been widely studied. Research on naming conventions (camelCase vs. snake\_case) suggests that while camelCase may aid novice comprehension, snake\_case supports faster reading for experts \cite{Binkley-camelCaseSnake_case, Binkley-identifierStyleComprehension}. Furthermore, statistical analyses have shown that identifier distributions follow Zipf’s Law, exhibiting properties similar to natural language text \cite{Dror-ZipfLaw, zipf_psycho-biology_1935}. This study extends these analyses by comparing how these statistical properties (e.g., identifier length, lexical density) vary across linguistic groups.

\section{Research Questions}

This study is guided by two primary research objectives, designed to isolate specific linguistic behaviors and broader structural trends.

\vspace{2mm}
\noindent \textbf{RQ1: Do specific linguistic differences between Mandarin and English lead to systematic differences in identifier naming practices?}
We hypothesize that the grammatical constraints of a developer's native language will influence their naming choices in the following areas:

\begin{enumerate}[label=\textbf{RQ1.\arabic*}, leftmargin=*]
    \item \textbf{Plurality:} Given that Mandarin lacks obligatory nominal plural marking, are Chinese developers less likely to use plural forms in identifiers (e.g., \texttt{dog} vs. \texttt{dogs})?
    
    \item \textbf{Question Formation (Booleans):} Mandarin employs different word orders and often omits copulas (e.g., ``is''). We investigate if this leads to different patterns for boolean variables (e.g., \texttt{screen\_off} vs. \texttt{is\_screen\_off}).
    
    \item \textbf{Verb Inflection:} Mandarin lacks morphological markers for tense. We examine whether Chinese developers are less likely to use past-tense forms (e.g., \texttt{processed}) in their identifiers.
\end{enumerate}

\vspace{2mm}
\noindent \textbf{RQ2: Are there broader structural and stylistic differences in naming practices between the two groups?}
Beyond specific grammatical features, we investigate general stylometric differences:

\begin{enumerate}[label=\textbf{RQ2.\arabic*}, leftmargin=*]
    \item \textbf{Conventions:} Differences in the adoption of camelCase and snake\_case.
    \item \textbf{Identifier Length:} Analysis of length across three dimensions: total character count, number of constituent hardwords, and average length per hardword.
    \item \textbf{Lexical Composition:} The distribution of dictionary words, abbreviations, single letters, and numeric digits.
    \item \textbf{Zipfian Distribution:} Differences in the frequency-rank distribution of identifiers, indicating potential divergence in ``Linguistic Economy'' \cite{Dorin-LinguisticEconomy}.
\end{enumerate}

\section{Methodology}
\label{sec:methodology}

\subsection{Overview}

To investigate the research questions, we employed a mixed-methods approach combining large-scale static analysis of source code with a targeted survey. This dual-pronged strategy allowed us to quantify observable naming patterns while probing the underlying linguistic mechanisms that are less discernible in raw code. First, we curated a dataset of Python repositories from GitHub to analyze identifier naming conventions across developers from China and the United States. This analysis targeted language-specific features—such as subject-object ordering and verb tense markings—alongside universal metrics like identifier length. Second, to validate these empirical findings and explore specific psycholinguistic phenomena (e.g., nominal plural marking and boolean naming patterns), we conducted a survey of developers from both linguistic backgrounds. Importantly, these two approaches are applied selectively rather than uniformly: while several research questions draw on both, others employ only one of the two, as appropriate. In particular, some phenomena cannot be reliably localized or measured in the GitHub corpus through static analysis—because the relevant constructions are difficult to identify unambiguously in raw source code—and are therefore investigated exclusively through the survey. The following sections detail the data collection, processing pipeline, and analytical frameworks employed.

\subsection{GitHub Dataset Construction}
\label{sec:github_data}

The quantitative phase of our research relied on a static analysis of Python repositories. We constructed a controlled corpus to isolate and compare naming practices between native English speakers and native Mandarin speakers.

\subsubsection{Cohort Identification and Data Collection}
\label{sec:data_collection}

\paragraph{Developer Filtering Pipeline}
Establishing comparable cohorts was critical to the validity of the linguistic comparison. We utilized the GitHub API to identify users contributing to original Python projects (excluding forks and mirrors) of moderate size and activity. The user search was restricted to accounts created before April 1, 2024. Repository snapshots were collected in December 2024. From this initial pool, we applied a multi-stage filtering process:

\begin{enumerate}
    \item \textbf{Location Resolution:} We processed free-form location data from user profiles using a custom classifier\footnote{\url{https://github.com/samyiin/IdentifyCountry.git}} that is based on GeoPy\footnote{\url{https://geopy.readthedocs.io/en/stable/}} to map strings to specific countries.
    \item \textbf{Cohort Verification:} To ensure linguistic representativeness, we verified the native language of the developers. For the U.S. cohort ($n=276$), we confirmed native English proficiency via direct email verification. For the China cohort ($n=300$), we inferred native Mandarin proficiency based on geolocation, a standard approximation in large-scale software mining.
\end{enumerate}

\paragraph{Identifier Extraction}
For the 576 identified developers, we harvested all public Python repositories. Nine of these developers produced no usable identifiers after parsing, so the GitHub analyses are based on 567 developers (275 U.S., 292 China). We developed a custom extraction tool\footnote{\url{https://github.com/samyiin/PythonIdentifierExtractor.git}} to parse the Abstract Syntax Tree (AST) and retrieve identifiers enriched with metadata. For every extracted token, the tool records the identifier name, syntactic role (e.g., variable, class, function), and structural context (e.g., nesting depth, enclosing block). 

\subsubsection{Analytical Framework}
\label{sec:analysis_methods}

\paragraph{User-Level Macro-Averaging}
Activity levels on GitHub follow a long-tail distribution, where a minority of developers contribute a disproportionate volume of code. To prevent these prolific contributors from skewing the linguistic analysis, we applied user-level balancing. We calculated statistics for each user individually and reported the macro-average across users, ensuring that each developer contributed equally to the final metrics.

\paragraph{Identifier Decomposition}
To analyze naming conventions, identifiers must be segmented into their constituent linguistic units. We adopted the taxonomy proposed by Lawrie et al.~\cite{Lawrie-Codequality2007a}:
\begin{itemize}
    \item \textbf{Hardwords:} Syntactically delineated substrings (e.g., in \texttt{hashtable\_entry}, the hardwords are \texttt{hashtable} and \texttt{entry}).
    \item \textbf{Softwords:} The conceptual semantic units comprising a hardword (e.g., \texttt{hashtable} decomposes into \texttt{hash} and \texttt{table}).
\end{itemize}
Operationally, hardwords were identified through deterministic parsing rules that split identifiers at underscores, digits, and capitalization transitions. Softwords were then inferred using our \textit{IdentifierNameNormalization} tool\footnote{\url{https://github.com/samyiin/IdentifierNameNormalization.git}}, which combines dictionary and abbreviation heuristics with LLM-based semantic parsing for ambiguous compounds and technical terms.

\paragraph{Syntactic and Lexical Analysis}
We employed Natural Language Processing (NLP) techniques to reconstruct the grammatical structure of identifiers:
\begin{itemize}
    \item \textbf{POS Tagging:} To determine the part-of-speech for softwords (e.g., identifying plural nouns), we utilized the NLTK WordNet interface. To minimize noise, tags were assigned only when the top three \texttt{wordnet.synsets} yielded consensus.
    \item \textbf{Word Frequency Benchmarking:} To contrast developer vocabulary with general English usage, we utilized the \texttt{wordfreq} library~\cite{wordfreq-software}, which aggregates frequency data from diverse corpora such as Wikipedia and Google Books.
\end{itemize}

\paragraph{Classification Pipeline}
We implemented a tiered classification strategy to categorize softwords and identifiers:
\begin{itemize}
    \item \textbf{Rule-Based:} Deterministic algorithms handled structural conventions (e.g., \texttt{snake\_case} detection) and numeric literals.
    \item \textbf{Dictionary-Based:} We validated standard English terms and reserved programming keywords using lookup tables against curated dictionaries\footnote{\url{https://github.com/samyiin/EnglishDictionary.git}}.
    \item \textbf{LLM-Based Semantic Parsing:} For complex disambiguation tasks—such as splitting concatenated hardwords or resolving ambiguous abbreviations—we leveraged a Large Language Model (LLM). This component\footnote{\url{https://github.com/samyiin/IdentifierNameNormalization.git}} acts as a semantic parser, processing tokens that fail heuristic filtering to balance computational efficiency with semantic accuracy.
\end{itemize}

\subsection{Survey Methodology}

To complement the findings from our code analysis, we conducted a targeted survey designed to capture specific linguistic features—such as nominal plural marking and boolean naming patterns—that are often ambiguous or unobservable in static code repositories. This approach allowed us to validate quantitative patterns with qualitative intent data.

\subsubsection{Survey Design}
\label{section:SurveyDesign}

The survey instrument was developed through an iterative pilot process. While initial exploratory phases examined a broad spectrum of linguistic influences, the final design focused on features that demonstrated significant divergence between native Chinese and native English speakers.

The final survey consisted of 12 questions distributed across three simulated programming scenarios:
\begin{enumerate}
    \item \textbf{Minesweeper Game:} Logic for cell states and grid management.
    \item \textbf{Social Media Platform:} User interactions similar to Instagram or Facebook.
    \item \textbf{Online Video Platform:} Content management similar to YouTube.
\end{enumerate}

\paragraph{Eliciting Linguistic Features}
Questions were designed to probe multiple linguistic dimensions simultaneously. For example, participants were asked to name a variable representing the state of a specific cell in Minesweeper. This context naturally elicits interrogative or state-based identifiers, allowing us to analyze Syntactic Ordering: Inverted constructions (e.g., \texttt{is\_cell\_flagged}) vs.\ canonical ordering (\texttt{cell\_is\_flagged}).

\paragraph{Mitigating Accessibility Bias}
Following Feitelson et al.\ \cite{Dror-HowDevChoseName}, we structured the survey to minimize ``accessibility bias,'' where the phrasing of a prompt primes the respondent's answer. To achieve this we avoided presenting specific word sequences. Contexts were broken into short, atomic sentences to minimize the suggestion of a preferred syntactic order. Also, prompts involving collections deliberately used singular phrasing (e.g., ``for each item'') to avoid biasing respondents toward plural morphological forms.

Furthermore, referencing Regev et al.\ \cite{Dror-UsingEnmoji}, we recognized that strict closed-ended questions can artificially reduce response variety. However, total open-endedness yields unstructured data that is difficult to quantify. Therefore, we combined open-ended and multiple-choice questions to balance analytical precision with natural variation. 

\subsubsection{Data Collection and Demographics}
\label{section:SurveyRecruit}

The survey was approved by the Ethics Committee of the Faculty of Computer Science and Engineering of the Hebrew University of Jerusalem. Consent to participate was confirmed by advancing from the introduction page to the survey body. 

\paragraph{Recruitment and Distribution}
Participants were recruited from two distinct linguistic cohorts:
\begin{itemize}
    \item \textbf{China and Taiwan:} Mainland-China responses were collected through Tencent Survey using professional developer social networks, with compensation of approximately \$3 USD. Taiwan responses were collected separately through Google Forms.
    \item \textbf{United States:} Administered via Google Forms and recruited through the Prolific research panel to ensure a verified developer demographic. Participants were offered \$6 USD, with responses subject to rejection if they failed quality-control criteria.
\end{itemize}
Native-language and residence eligibility were assessed from participants' self-reported background information.

\begin{figure}[htbp]
    \centering
    \includegraphics[width=0.7\textwidth]{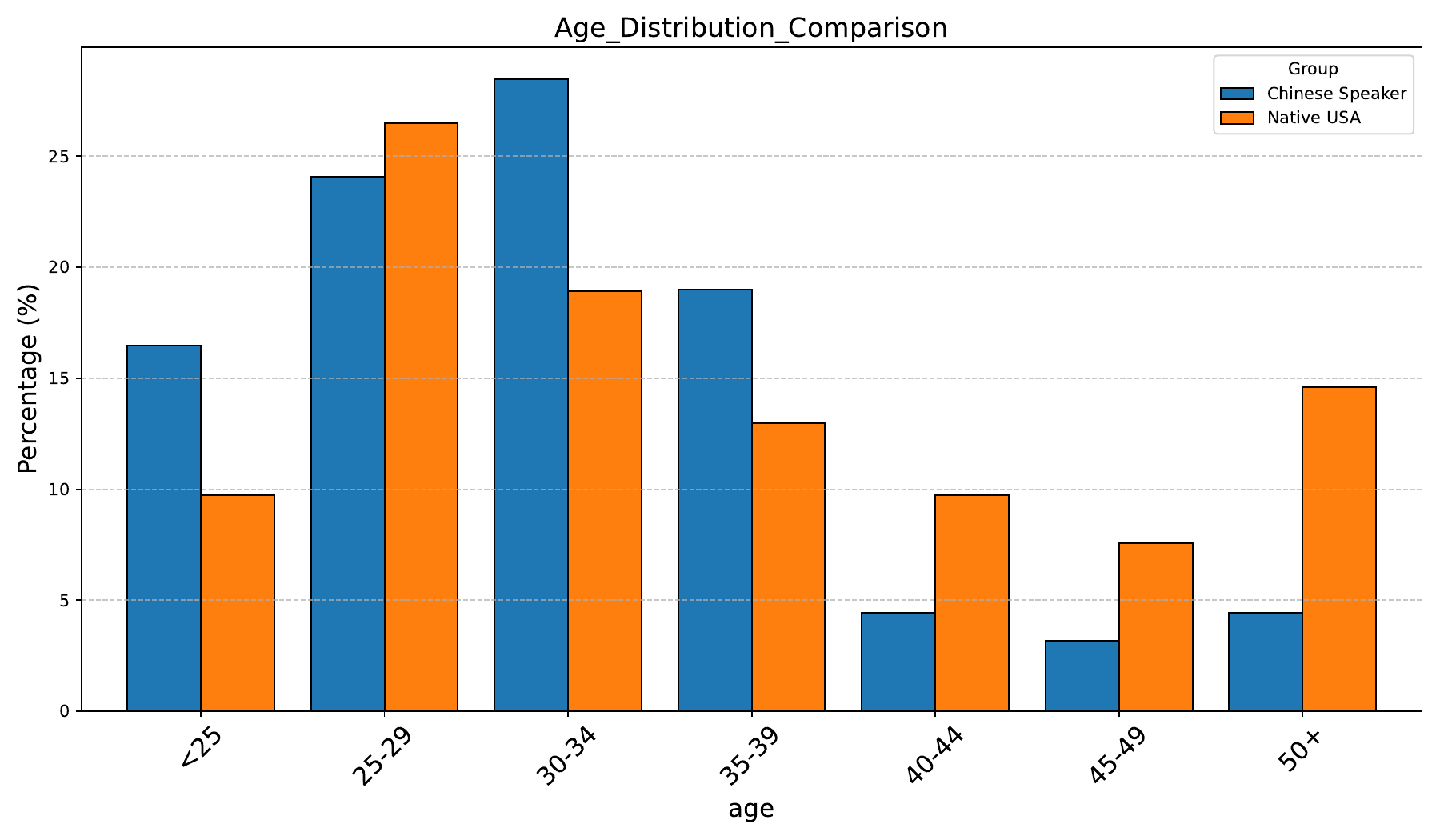}
    \caption{Comparison of age distribution between cohorts.}
    \label{fig:Age_Distribution_Comparison}
\end{figure}

\begin{figure}[htbp]
    \centering
    \includegraphics[width=0.7\textwidth]{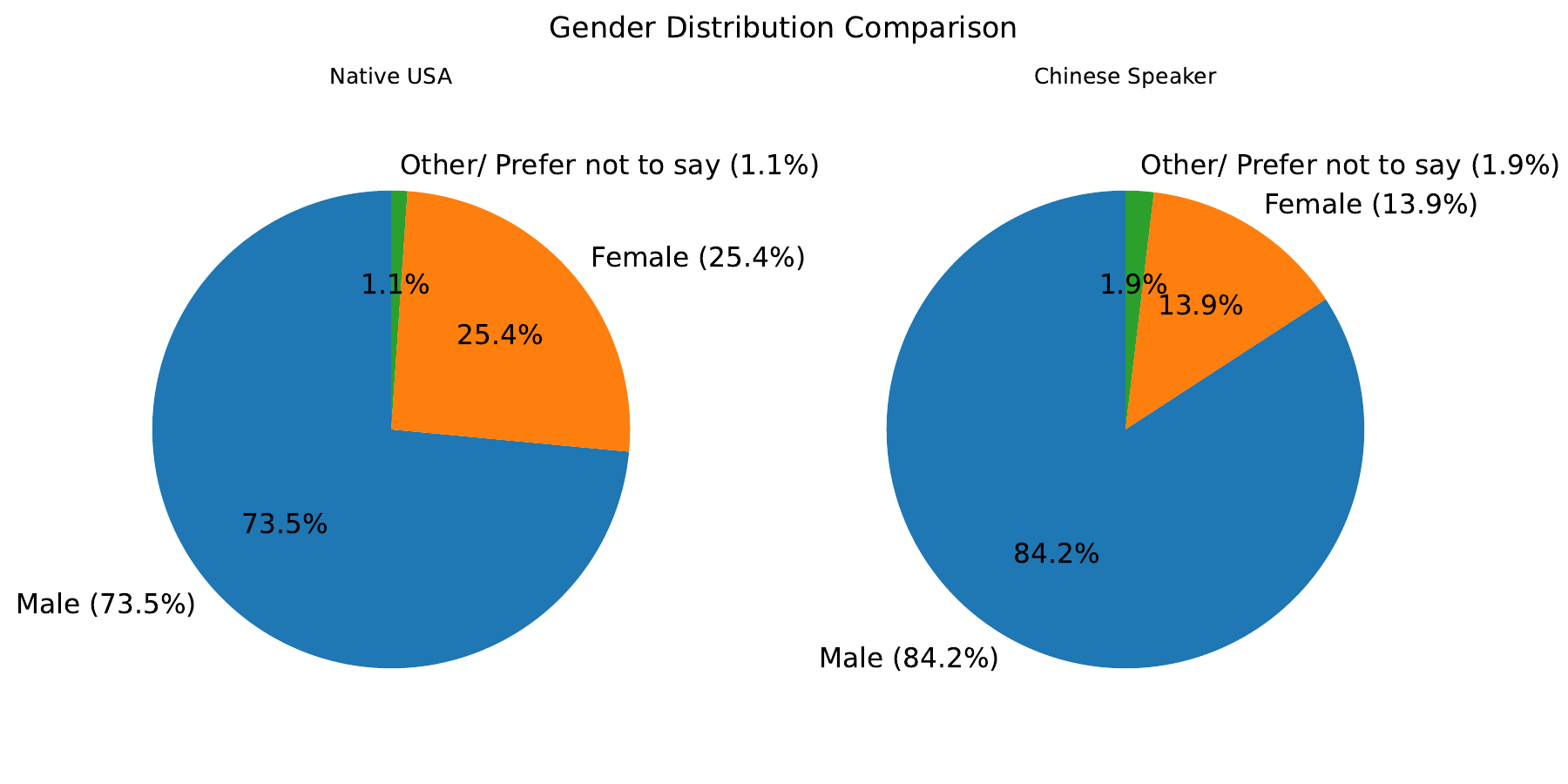}
    \caption{Comparison of gender composition between cohorts.}
    \label{fig:Gender_distionbution_comparison}
\end{figure}

\begin{figure}[htbp]
    \centering
    \includegraphics[width=0.7\textwidth]{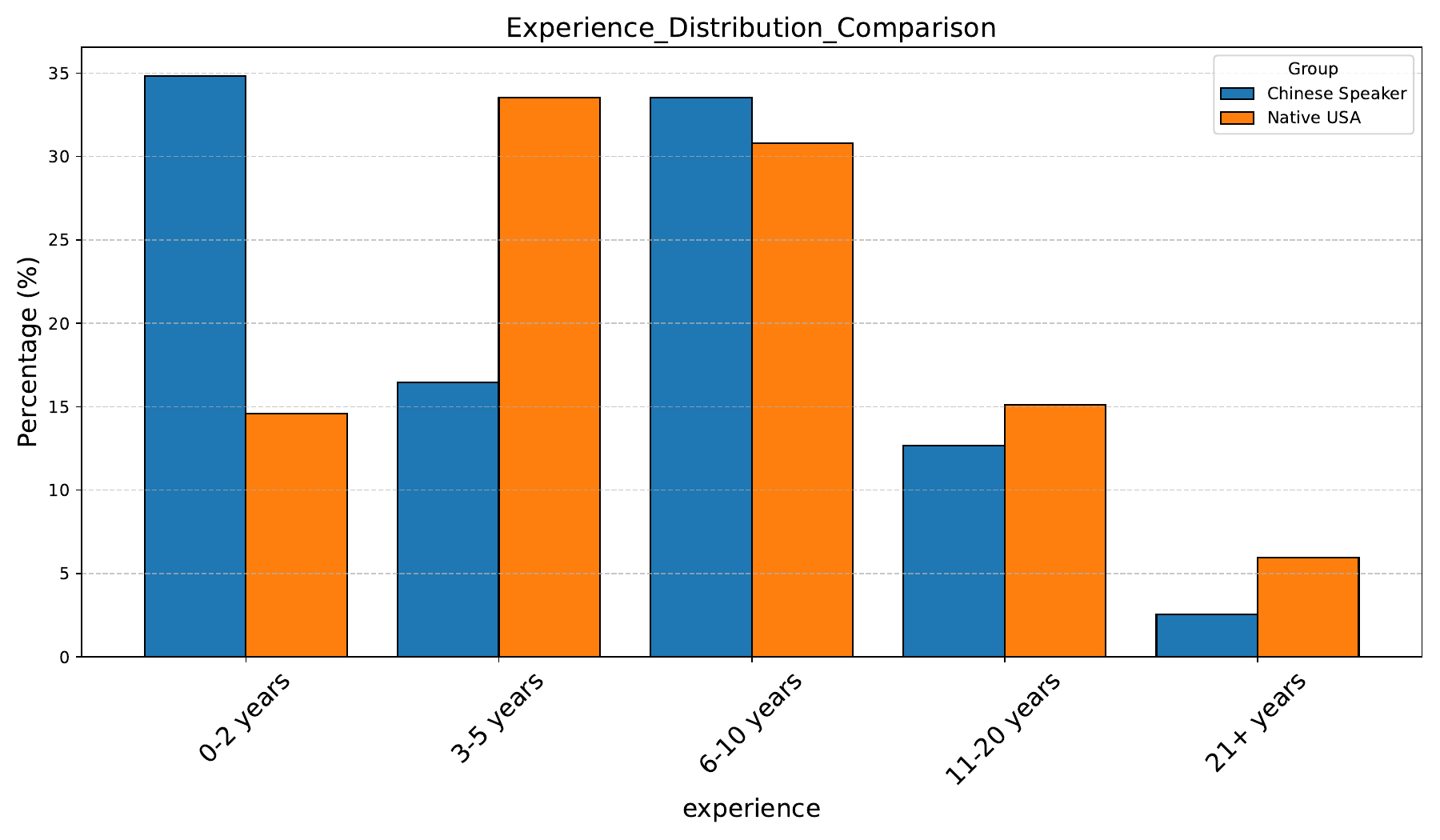}
    \caption{Comparison of years of professional experience between cohorts.}
    \label{fig:Experience_Distribution_Comparison}
\end{figure}

\paragraph{Participant Demographics}
The three original survey exports contain 406 submissions: 215 from the U.S. survey, 151 from mainland China, and 40 from Taiwan. After cleaning and merging, the survey-analysis file contains 358 responses: 185 labeled \texttt{NativeUSA}, 124 labeled \texttt{MainlandChinese}, 34 labeled \texttt{Taiwanese}, and 15 with other or ambiguous background labels. The demographic figures combine the mainland-China and Taiwan responses into a Chinese-speaking cohort ($n=158$) and exclude the other or ambiguous labels. The question-level analyses compare the \texttt{NativeUSA} and \texttt{MainlandChinese} groups and apply additional task-specific normalization and coding filters; their resulting sample sizes are therefore reported separately for each analysis. Demographic distributions—including gender, age, and years of professional experience—are presented in Figures \ref{fig:Age_Distribution_Comparison}, \ref{fig:Gender_distionbution_comparison}, and \ref{fig:Experience_Distribution_Comparison}.

The two cohorts were not perfectly demographically matched: Chinese respondents skewed younger and included a larger share of developers with 0--2 years of professional experience, while the U.S. cohort contained a larger proportion of older, more experienced respondents. We therefore consider age and professional experience as potential demographic confounds when interpreting differences in naming practices.

\subsubsection{Data Preprocessing and Analysis Strategy}
\label{section:surveyAnalysis}

\paragraph{Data Curation and Normalization}
Prior to analysis, the raw survey data underwent a rigorous cleaning and normalization process. We first filtered the dataset to exclude nonsensical or irrelevant responses. Subsequently, we normalized the remaining entries to ensure formatting consistency. This involved stripping extraneous syntactic elements—such as type declarations (e.g., \texttt{int isVideoPlaying}), boolean operators (e.g., \texttt{== False}), and non-English characters—to isolate the core identifiers (e.g., \texttt{isVideoPlaying}) required for linguistic analysis.

\paragraph{Linguistic and Grammatical Standardization}
To perform quantitative analysis on the open-ended responses, we developed a schema to standardize free-text identifiers. We adopted and extended the conceptual mapping approach proposed by Feitelson et al.~\cite{Dror-HowDevChoseName}. While their methodology links words to underlying semantic meanings to analyze naming trends, our approach introduces a second dimension: \textit{grammatical function}.

We implemented a two-stage mapping process designed to capture both semantic and morphological nuances:

\begin{itemize}
    \item \textbf{Morphological Concept Mapping:} In the first step, words are mapped to a conceptual form while strictly preserving morphological distinctions. Unlike traditional conceptual mapping, which might unify \texttt{coordinate} and \texttt{coordinates} under a single tag, we assign distinct tags (e.g., \texttt{<coordinate>} vs.\ \texttt{<coordinates>}). This granularity is essential for supporting the subsequent analysis of grammatical structure.

    \item \textbf{Grammatical Role Assignment:} In the second step, the conceptual forms are mapped to specific grammatical roles. For example, \texttt{<coordinate>} is classified as \texttt{<singular\_noun>} and \texttt{<coordinates>} as \texttt{<plural\_noun>}.
\end{itemize}

This hierarchical structure allows us to adjust the granularity of our analysis based on the specific requirements of each Research Question (RQ). For RQs focused on pluralization, we retain the distinction between singular and plural forms; for other analyses, we can abstract away from number when only syntactic or semantic function is required.

\subsection{Statistical Methodology}
\label{sec:statistical_methodology}

To rigorously evaluate the differences in identifier naming practices between Chinese and American developers, we adopted a dual approach focusing on both statistical significance and practical effect size. This checks whether observed differences are distinguishable from random noise and whether their magnitude is large enough to have real-world implications for software engineering.

\subsubsection{Quantifying Differences (Effect Size)}
To capture the magnitude of divergence between the two cohorts, we utilized two complementary metrics: \textit{Relative Percentage Change} and \textit{Symmetric Difference}.

\paragraph{Relative Percentage Change}
We utilized the American developer data as a baseline to contextualize the naming practices of Chinese developers. This metric indicates the directional shift relative to the standard English baseline:
\begin{equation}
\label{eq:pct_change}
\Delta_{\text{rel}} = \frac{\text{Value}_{\text{China}} - \text{Value}_{\text{USA}}}{\text{Value}_{\text{USA}}}
\end{equation}

\paragraph{Symmetric Difference}
To provide a direction-agnostic measure of divergence, we calculated the symmetric difference (also known as the relative percent difference). This treats both cohorts equally, quantifying the absolute difference relative to their mean:
\begin{equation}
\label{eq:sym_diff}
\Delta_{\text{sym}} = \frac{|\text{Value}_{\text{China}} - \text{Value}_{\text{USA}}|}{0.5 \times (\text{Value}_{\text{China}} + \text{Value}_{\text{USA}})}
\end{equation}

\subsubsection{Statistical Inference}
\label{subsec:inference}

We assessed statistical significance using non-parametric permutation tests. This approach avoids assumptions regarding the underlying distribution of linguistic features in source code (e.g., normality), which is particularly important for categorical data such as abbreviation usage.

For each linguistic feature, the null hypothesis ($H_0$) posits that there is no difference in usage frequency between native Chinese and native English speakers. To test this, we:
\begin{enumerate}
    \item Calculated the observed difference in proportions (or means) between the actual country groups.
    \item Generated an empirical null distribution by randomly permuting the country labels across all participants $N$ times (simulating a scenario where group assignment is irrelevant).
    \item Recalculated the test statistic for each permutation.
\end{enumerate}

The $p$-value was derived as the proportion of permuted test statistics that were at least as extreme as the observed statistic:
\begin{equation}
\label{eq:p_value}
p = \frac{1}{N} \sum_{i=1}^{N} \mathbb{I}(|t_{\text{perm}}^{(i)}| \geq |t_{\text{obs}}|)
\end{equation}
where $\mathbb{I}$ is the indicator function, $t_{\text{perm}}$ is the statistic from randomized data, and $t_{\text{obs}}$ is the observed statistic.

\subsubsection{Interpretability and Multiple Comparisons}
\label{subsec:comparisons}

Our analysis distinguishes between statistical evidence and practical importance. Given the large sample sizes often available in software repository mining, very small differences can yield small $p$-values. We therefore interpret statistical results together with effect sizes, relative differences, and qualitative comparison between American and Chinese developers.

We report exact, unadjusted $p$-values rather than applying formal multiple-comparison corrections such as Bonferroni or FDR. This choice reflects the role of the tests in the analysis. The individual comparisons are not treated as a set of interchangeable discoveries from which isolated significant findings are selected. Instead, they operationalize a small number of theoretically motivated research questions derived \textit{a priori} from known typological differences between Mandarin Chinese and English. Accordingly, the $p$-values are used as descriptive measures of evidence for planned comparisons, not as binary accept/reject decisions under a familywise error criterion.

This approach does not eliminate the risk of false positives. Rather, we address that risk interpretively: emphasis is placed on the magnitude and direction of effects, consistency across related measures, and alignment with linguistic expectations. Findings are therefore presented as converging evidence for broader naming patterns, not as standalone claims justified solely by whether an individual $p$-value crosses a significance threshold.

\section{Results}

\subsection{Plural Expressions in Practice}
\subsubsection{Theoretical Background and Motivation}
The typological differences between Mandarin Chinese and English regarding number marking provide a compelling lens for investigating how a developer's native language influences programming practice. In English, nominal plural marking is grammatically mandated for count nouns, typically via the \emph{-s} suffix (e.g., ``book'' vs. ``books''). In contrast, Mandarin nouns are generally number-neutral; plurality is typically inferred from context or indicated via optional markers rather than morphological changes to the noun itself \cite{wals-34-pluralNoun}.

Given this divergence, we investigate whether native Mandarin speakers are less likely to use plural forms in identifier names (e.g., \texttt{array\_of\_dog} instead of \texttt{array\_of\_dogs}). We address this through a dual-methodology approach: a large-scale archival analysis of GitHub repositories and a controlled naming survey.

\subsubsection{GitHub Analysis}

\paragraph{Methodology}
To assess naming patterns in the wild, we analyzed a corpus of identifiers authored by developers from the USA and China. Noun-based identifiers were extracted and classified as singular or plural using the WordNet lexical database via the NLTK library. An identifier was marked as plural if its constituent noun utilized plural morphology. We then calculated the proportion of plural usage across both cohorts to identify systematic naming variances.

\paragraph{Results}
Table~\ref{tab:plural_nouns_github} summarizes the usage of nominal plural markings. We observed a lower frequency of pluralization among Chinese developers ($15.59\%$) compared to American developers ($16.80\%$).

\begin{table}[ht]
\scriptsize
\centering
\caption{Nominal plural marking in GitHub identifiers: USA vs. China.}
\label{tab:plural_nouns_github}
\begin{tabular}{lcccccc}
\toprule
& \multicolumn{2}{c}{\textbf{USA}} & \multicolumn{2}{c}{\textbf{China}} & & \\
\textbf{Category} & \textbf{Sample Size} & \textbf{\%} & \textbf{Sample Size} & \textbf{\%} & \textbf{\% Change} & \textbf{\textit{p}-value} \\
\midrule
Plural Marking & 204,275 & 16.80\% & 171,820 & 15.59\% & --7.20\% & 0.0564 \\
\bottomrule
\end{tabular}
\end{table}

The observed relative decrease of $7.20\%$ ($p = 0.0564$) suggests a trend where Chinese-speaking programmers are less likely to employ plural forms. While the \textit{p}-value sits just above the traditional $0.05$ threshold, the consistency of the trend across a massive sample size ($N > 370,000$) warrants further investigation via controlled experimentation.

\subsubsection{Survey Experiment}

\paragraph{Methodology}
To isolate the linguistic effect from project-specific naming conventions, we conducted a survey where participants named variables for three distinct scenarios: \emph{Minesweeper} (storing coordinate tuples), \emph{Social Media} (storing user followers), and \emph{Video Player} (storing available formats). Prompts were carefully phrased to avoid priming specific nouns, instead describing the data's nature (e.g., ``a set of all such tuples''). Responses were manually cleaned and mapped to \texttt{plural} or \texttt{singular} categories.

\paragraph{Results}
The survey results, detailed in Table~\ref{tab:plural_survey}, reveal a stark and statistically significant divergence between the two groups. 

\begin{table}[ht]
\scriptsize
\centering
\caption{Comparison of plural noun usage in survey responses.}
\label{tab:plural_survey}
\begin{tabular}{lcccccc}
\toprule
& \multicolumn{2}{c}{\textbf{USA}} & \multicolumn{2}{c}{\textbf{China}} & & \\
\textbf{Scenario} & \textbf{Sample Size} & \textbf{\%} & \textbf{Sample Size} & \textbf{\%} & \textbf{\% Change} & \textbf{\textit{p}-value} \\
\midrule
Minesweeper & 152 & 58.55\% & 95 & 31.58\% & --46.07\% & 0.0013 \\
Social Media & 114 & 68.42\% & 61 & 27.87\% & --59.27\% & 0.0003 \\
Video Player & 84 & 78.57\% & 51 & 50.98\% & --35.12\% & 0.0029 \\
\bottomrule
\end{tabular}
\end{table}

Across all tasks, American respondents used plural nouns significantly more frequently than Chinese respondents. The disparity was most pronounced in the \textit{Social Media} task, where plural usage dropped from $68.42\%$ (USA) to $27.87\%$ (China), representing a relative decrease of $59.27\%$ ($p < 0.001$). These findings strongly support the hypothesis that the lack of obligatory plural marking in Mandarin grammar transfers to the naming of collection-based variables in source code.

\subsection{Interrogative Word Order in Boolean Identifiers}

\subsubsection{Theoretical Background and Motivation}
English and Mandarin Chinese exhibit fundamental differences in the syntactic structures used to form yes-no questions. In English, the primary mechanism is \textit{Subject-Auxiliary Inversion}, where the auxiliary or copula verb (e.g., ``is'') is moved to the front of the sentence (e.g., ``The cell is flagged'' becomes ``Is the cell flagged?''). 

In contrast, Mandarin Chinese maintains a canonical word order. Questions are typically formed by appending a final interrogative particle such as \textit{嗎} (ma) or by employing an \textit{A-not-A} construction (e.g., \emph{他是不是學生？}, \textit{tā shì bu shì xuéshēng?}—literally, ``He is-not-is a student?''). Because boolean identifiers in source code often serve as implicit questions (e.g., \texttt{is\_enabled}), we hypothesize that these native linguistic structures influence how developers order components within an identifier. Specifically, we investigate whether the English-centric ``is-noun-state'' pattern (interrogative order) is less prevalent among native Mandarin speakers compared to the ``noun-is-state'' pattern (declarative order).

\subsubsection{Survey Experiment}

\paragraph{Methodology}
To evaluate word order preferences, we designed a set of closed-ended reordering tasks across three scenarios (Minesweeper, Social Media, and Video Player). Participants were provided with four mandatory components: a verb (e.g., ``check''), a head noun (e.g., ``cell''), the copula (``is''), and a state descriptor (e.g., ``flagged''). 

The instructions were carefully neutralized to avoid priming. For example, rather than asking participants to ``check if the cell is flagged'' (which favors the interrogative order), we used phrases such as ``check the status of the cell.'' Participants were required to reorder these words into a coherent identifier. Because the analysis concerned the position of the copula ``is'' relative to the head noun, the placement of ``check'' was not included in the classification. We therefore classified responses according to the ordering of the remaining components: the Interrogative Pattern (\texttt{is\_noun\_state}) versus the Declarative Pattern (\texttt{noun\_is\_state}).

\paragraph{Results}

Table~\ref{tab:is_noun_state} summarizes the preference for the ``is-noun-state'' pattern across the two demographic groups.

\begin{table}[H]
\scriptsize
\centering
\begin{tabular}{lcccccc}
\toprule
& \multicolumn{2}{c}{\textbf{USA}}
& \multicolumn{2}{c}{\textbf{China}}
& & \\
\textbf{Scenario}
& \textbf{Count}
& \textbf{\%}
& \textbf{Count}
& \textbf{\%}
& \textbf{\% Change}
& \textbf{p-value} \\
\midrule
Minesweeper   & 168 & 64.29\% & 89  & 34.83\% & –45.82\% & <0.0001 \\
Social Media  & 165 & 64.85\% & 86  & 26.74\% & –58.76\% & <0.0001 \\
Video Player  & 171 & 67.84\% & 99  & 33.33\% & –50.86\% & <0.0001 \\
\bottomrule
\end{tabular}
\caption{Usage rates of the interrogative "is-noun-state" pattern (e.g., \texttt{isCellFlagged}) by group.}
\label{tab:is_noun_state}
\end{table}

The data reveal a stark and statistically significant divergence ($p < 0.0001$ across all scenarios) between American and Chinese developers. American developers demonstrate a consistent preference for the interrogative pattern, with roughly two-thirds (64--68\%) adopting the \texttt{is\_noun\_state} structure. Conversely, Chinese developers preferred this pattern in only approximately one-third of cases (27--35\%).

This suggests a fundamental difference in the mental models applied to identifier construction. While American developers appear to lean into the English grammatical rule of subject-auxiliary inversion for questions, Chinese developers favor a structure that mirrors the canonical word order of Mandarin, where the subject precedes the verb even in interrogative contexts. This finding indicates that native linguistic interference is a primary factor in the structural variance of boolean identifiers.

\subsection{Copula Verb Omission}

\subsubsection{Theoretical Background and Motivation}
In English syntax, a copula verb (a form of ``to be'') is strictly required to link a subject to a predicate adjective (e.g., ``He is tired''). Conversely, Mandarin Chinese typically omits the copula when the predicate is an adjective. The Chinese equivalent uses the structure \emph{subject + intensifier + adjective} (e.g., \emph{他很累}, tā hěn lèi, which translates literally to ``He very tired'') \cite{wals-120-is}. 

We hypothesized that this fundamental syntactic divergence influences identifier naming conventions. Specifically, we posited that Chinese developers are more likely to mirror their native linguistic patterns by omitting the copula in boolean identifiers (e.g., preferring \texttt{screen\_off} over \texttt{screen\_is\_off}).

\subsubsection{Survey Experiment}
\paragraph{Methodology}
To test this hypothesis, we analyzed responses from the open-ended coding tasks described in the survey methodology. Participants were presented with three distinct scenarios and asked to name a function responsible for checking the state of a specific entity. 

To mitigate accessibility bias, the prompts provided context through behavioral descriptions (e.g., renaming a \texttt{UNNAMED\_FUNCTION}) rather than prescriptive natural language instructions. This allowed participants to construct names freely without being primed to include or exclude specific grammatical elements. We parsed the resulting function names to quantify the rate of copula omission, categorizing names that lacked the verb ``is'' (e.g., \texttt{cell\_flagged}) against those that included it.

\paragraph{Results}
Table~\ref{tab:copula_omission_scenarios} presents the comparative analysis of copula omission rates between American and Chinese developers. The data reveal a distinct and consistent trend: Chinese participants omitted the copula verb at notably higher frequencies than their American counterparts across all three scenarios.

This difference reached statistical significance in the Minesweeper ($p = 0.0027$) and Video Player ($p = 0.0080$) scenarios. In the Social Media scenario, while the p-value ($p = 0.0617$) fell just outside the standard threshold for significance, the directionality of the data remains consistent with the broader findings.

From a practical standpoint, the effect size is substantial. In the statistically significant scenarios, the omission rate among Chinese developers was approximately 14 to 16 percentage points higher than that of US developers. These findings strongly suggest that the optional nature of the copula in Chinese adjectival predicates exerts a measurable influence on English identifier naming practices among native Chinese speakers.

\begin{table}[H]
\scriptsize
\centering
\caption{Copula verb omission rates in identifier naming across different scenarios and participant groups.}
\label{tab:copula_omission_scenarios}
\begin{tabular}{lcccccc}
\toprule
& \multicolumn{2}{c}{\textbf{USA}}
& \multicolumn{2}{c}{\textbf{China}}
& & \\
\textbf{Scenario}
& \textbf{Sample Size}
& \textbf{\%}
& \textbf{Sample Size}
& \textbf{\%}
& \textbf{\% Change}
& \textbf{p-value} \\
\midrule
Minesweeper     & 153 & 45.10\% & 97  & 61.86\% & +16.76 & 0.0027 \\
Social Media    & 166 & 69.28\% & 104 & 78.85\% & +9.57  & 0.0617 \\
Video Player    & 170 & 51.76\% & 101 & 66.34\% & +14.58 & 0.0080 \\
\bottomrule
\end{tabular}
\end{table}

\subsection{Tense Marking in Identifier Naming}

\subsubsection{Theoretical Background and Motivation}
English and Mandarin Chinese differ fundamentally in how they encode temporal information. English morphology typically marks the simple past tense via the \emph{-ed} suffix on regular verbs (e.g., \emph{walk} becomes \emph{walked}). In contrast, Mandarin verbs are morphologically invariable; they do not undergo inflection to indicate tense. Instead, temporal context is established through adverbs (e.g., \emph{昨天}, ``yesterday'') or aspectual particles such as \emph{了} (le), as observed in \emph{他昨天去學校了} (``He \textit{goes} to school yesterday'') \cite{Chinese-gender-tense, Chinese-past}.

We hypothesize that in identifier naming, this contrast leads to a specific prediction: because Mandarin does not morphologically mark tense, Chinese developers may be less likely to use English past-tense verb forms (e.g., \texttt{data\_processed}) than base forms (e.g., \texttt{data\_process}).

\subsubsection{GitHub Analysis}

\paragraph{Methodology}
To test this hypothesis, we analyzed the prevalence of regular past tense verb forms ending in \texttt{-ed} (e.g., \texttt{created}, \texttt{updated}) across codebases authored by Chinese-speaking and English-speaking developers. 

We utilized the WordNet lexical database via the NLTK library to identify valid verbal morphology. An identifier subword was categorized as a past-tense verb if it ended in \texttt{-ed} and appeared as a verb in the top three synsets returned by \texttt{wordnet.synsets}. We then calculated the percentage of identifiers containing such past-tense markings for each developer group to determine if significant frequency differences existed.

\paragraph{Results}
Table~\ref{tab:past_tense_ed_usage} presents the comparative usage of past tense \texttt{-ed} verb forms in identifiers between United States (English-speaking) and Chinese developers.

\begin{table}[H]
\scriptsize
\centering
\setlength{\tabcolsep}{5pt}
\begin{tabular}{lcccccc}
\toprule
& \multicolumn{2}{c}{\textbf{USA}} 
& \multicolumn{2}{c}{\textbf{China}} 
& & \\
\textbf{Category} 
& \textbf{Sample Size} 
& \textbf{\%} 
& \textbf{Sample Size} 
& \textbf{\%} 
& \textbf{\% Change} 
& \textbf{p-value} \\
\midrule
Verb Inflection: Past Tense (\texttt{-ed}) & 44{,}094 & 9.57\%  & 37{,}505 & 6.19\%  & –35.34 & 0.0003 \\
\bottomrule
\end{tabular}
\caption{Comparison of past tense \texttt{-ed} verb usage in identifiers between USA and China.}
\label{tab:past_tense_ed_usage}
\end{table}

The analysis reveals a statistically significant difference in naming practices ($p = 0.0003$). English-speaking developers in the USA utilized past-tense forms in 9.57\% of the analyzed identifiers ($N = 44{,}094$), whereas Chinese developers did so in only 6.19\% of cases ($N = 37{,}505$). This represents a substantial 35.34\% decrease in the relative frequency of past-tense marking among Chinese developers. 

These results provide strong evidence that the lack of morphological tense marking in the Mandarin language correlates with a reduced tendency to encode tense morphologically in English source code identifiers.

\subsection{Naming Conventions}
\label{sec:NamingConventions}

\subsubsection{Theoretical Background and Motivation}
The formatting of identifiers, typically referred to as naming conventions, constitutes a foundational element of source code legibility and software maintenance. Dominant patterns such as \texttt{camelCase} and \texttt{snake\_case} have been the subject of significant empirical study, with evidence suggesting a possible cognitive trade-off: \texttt{camelCase} may facilitate higher comprehension accuracy for novice programmers, whereas \texttt{snake\_case} was observed to enable increased reading speeds among experienced developers \cite{Binkley-camelCaseSnake_case, Binkley-identifierStyleComprehension}. 

Beyond cognitive efficiency, stylistic consistency is a primary metric of code quality; deviations from established conventions are frequently categorized as technical debt or violations of best practices \cite{Butler-identifierAffectsCodeQuality2010, RalfSecondaryButler1}. At the same time, not every mixing of naming conventions should be interpreted as an error: descriptive studies of identifier vocabularies suggest that such mixing may be used to create effects like namespaces \cite{Dror-ZipfLaw}. 

While the Python ecosystem is governed by the PEP 8 standard, the degree to which developers adhere to these guidelines often fluctuates based on institutional norms or individual educational backgrounds. This section investigates whether these stylistic proclivities are influenced by a developer's linguistic or regional origin. Specifically, we address the following: Are there observable differences in the adoption of naming conventions (e.g., camelCase vs. snake\_case) between Chinese and American developers?

\subsubsection{GitHub Analysis}

\paragraph{Methodology}
We analyzed identifier naming styles across our GitHub repository dataset. To ensure a rigorous comparison, we programmatically classified each identifier into five categories: \texttt{lowercase}, \texttt{snake\_case}, \texttt{camelCase}, \texttt{PascalCase}, and \texttt{SCREAMING\_SNAKE\_CASE}, using a regex-based classification engine.

Single-word identifiers classified as \texttt{lowercase} were excluded from this naming-convention analysis; single-word identifiers with capitalization, such as \texttt{Camel}, were retained.

\paragraph{Results}

\begin{figure}[!htbp]
\centering
\includegraphics[width=0.8\textwidth]{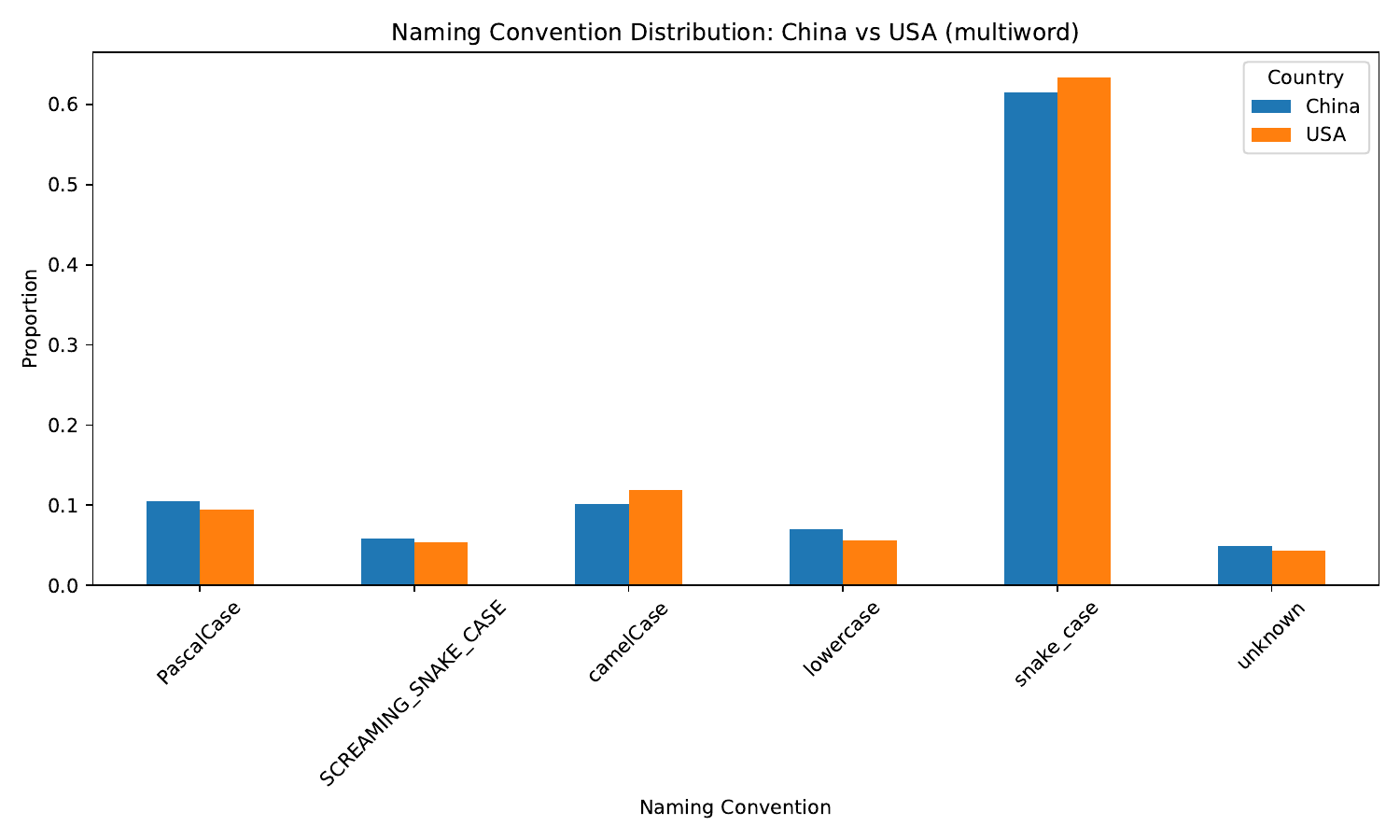}
\caption{Naming conventions comparison (multi-hardword)}
\label{fig:naming_convention_multiword}
\end{figure}

The distribution of naming conventions after excluding single-word \texttt{lowercase} identifiers is illustrated in Figure~\ref{fig:naming_convention_multiword}. Our analysis reveals several key insights:

\begin{itemize}
    \item \textbf{Universal Dominance of \texttt{snake\_case}:} For both populations, \texttt{snake\_case} is the primary convention, appearing in over 60\% of multi-word identifiers. This suggests that the Python community's PEP 8 conventions exert a stronger influence than regional or linguistic backgrounds.
    
    \item \textbf{Differences in Secondary Styles:} Despite the predominance of \texttt{snake\_case} in both cohorts, modest differences appeared in secondary conventions, with \texttt{camelCase} occurring somewhat more often in the U.S. cohort than in the Chinese cohort.
    
    \item \textbf{Non-standard Grouping:} Chinese developers show a slightly higher frequency of using unseparated \texttt{lowercase} for multi-word strings (e.g., \texttt{username} instead of \texttt{user\_name}) and \texttt{SCREAMING\_SNAKE\_CASE}. 
\end{itemize}

These findings indicate that while global coding standards provide a baseline of uniformity, the ``residual'' stylistic choices—the secondary conventions developers fall back on—differ across cultural lines. This may reflect differences in early CS education or the influence of other dominant languages (such as Java's influence on \texttt{camelCase} usage) within different regional ecosystems.

\subsection{Cross-Cultural Variations in Identifier Length}

\subsubsection{Theoretical Background and Motivation}
Identifier nomenclature represents a fundamental optimization problem in software engineering, requiring a balance between informativeness and brevity. Prior research has quantified this trade-off by analyzing naming efficiency through average identifier length and lexical structure \cite{Dror-HowDevChoseName, Dror-ReproducingHowDev, japanese-Java_scope}, establishing that these naming choices exert a measurable influence on overall code quality \cite{Butler-identifierAffectsCodeQuality2010}.

The cognitive load associated with identifier length is dual-natured. While extended identifiers enhance descriptiveness, they can paradoxically impede readability and strain developer recall \cite{binkley-identifierLengthMemory, Dror-NameRelocation, Kawamoto-Concise, Hofmeister-Abbreviation}. Conversely, although concise names reduce visual clutter, they frequently suffer from semantic dilution and ambiguity, which can increase the likelihood of defects \cite{Hofmeister-Abbreviation, Martin-CleanCode, japan-changeProness}. 

Current industry standards propose a context-sensitive heuristic to resolve this tension. Proponents of ``Clean Code" suggest that identifier verbosity should be proportional to its scope; specifically, wider or public-facing scopes need to ensure high precision, while identifiers with local scope can favor brevity \cite{Martin-CleanCode, Dror-Reanalysis}.

Despite these established norms, there is a significant gap in understanding how cultural and linguistic backgrounds influence these naming decisions. This research seeks to address this gap by performing a comparative analysis of identifier length conventions between Chinese and American developers, exploring whether regional programming cultures diverge in their approach to this fundamental trade-off.

\subsubsection{GitHub Analysis}

\paragraph{Methodology}
To quantify naming patterns across regions, we analyzed projects authored by Chinese-speaking and English-speaking developers using three distinct metrics:
\begin{itemize}
    \item \textbf{Character Length:} The total number of characters in the identifier.
    \item \textbf{Hardword Length:} The average length of the constituent sub-terms (parsed via camelCase or snake\_case).
    \item \textbf{Word Count:} The total number of hardwords composing the name.
\end{itemize}

\paragraph{Results}
Our analysis, summarized in Table \ref{tab:zipf_length_metrics}, reveals a nuanced relationship between developer background and identifier structure.

\begin{table}[ht]
\scriptsize
\centering
\caption{Comparative Analysis of Identifier Length Metrics}
\label{tab:zipf_length_metrics}
\begin{tabular}{lcccccc}
\toprule
& \multicolumn{2}{c}{\textbf{USA}} & \multicolumn{2}{c}{\textbf{China}} & & \\
\cmidrule(lr){2-3} \cmidrule(lr){4-5}
\textbf{Metric} & \textbf{N} & \textbf{Mean} & \textbf{N} & \textbf{Mean} & \textbf{\% $\Delta$} & \textbf{$p$-value} \\
\midrule
Total Character Length      & 221,280 & 6.65 & 185,562 & 6.42 & $-3.43\%$ & 0.0609 \\
Hardword Character Length   & 321,264 & 4.63 & 273,105 & 4.41 & $-4.55\%$ & 0.0010 \\
Hardword Count per Name     & 221,280 & 1.43 & 185,562 & 1.45 & $+1.30\%$ & 0.3014 \\
\bottomrule
\end{tabular}
\end{table}

The clearest difference in Table \ref{tab:zipf_length_metrics} appears at the hardword level: Chinese developers use slightly shorter hardwords on average than American developers ($4.41$ vs. $4.63$ characters; $p = 0.0010$). Although the absolute difference is modest ($0.22$ characters, or $4.55\%$), its consistency across a large corpus suggests a measurable tendency toward more lexically compact terms.

This preference for brevity at the component level translates into shorter overall identifier lengths for the Chinese cohort ($6.42$ vs. $6.65$). While this result falls just outside the standard significance threshold ($p = 0.0609$), it indicates a strong trend consistent with the hardword findings.

Developer experience was not measured for the GitHub cohort. Because prior work has found that less experienced developers tend to choose slightly shorter identifiers with slightly fewer concepts \cite{Dror-HowDevChoseName}, experience remains a possible unmeasured confound when interpreting the length-related findings.

\begin{figure}[ht]
    \centering
    \includegraphics[width=\textwidth]{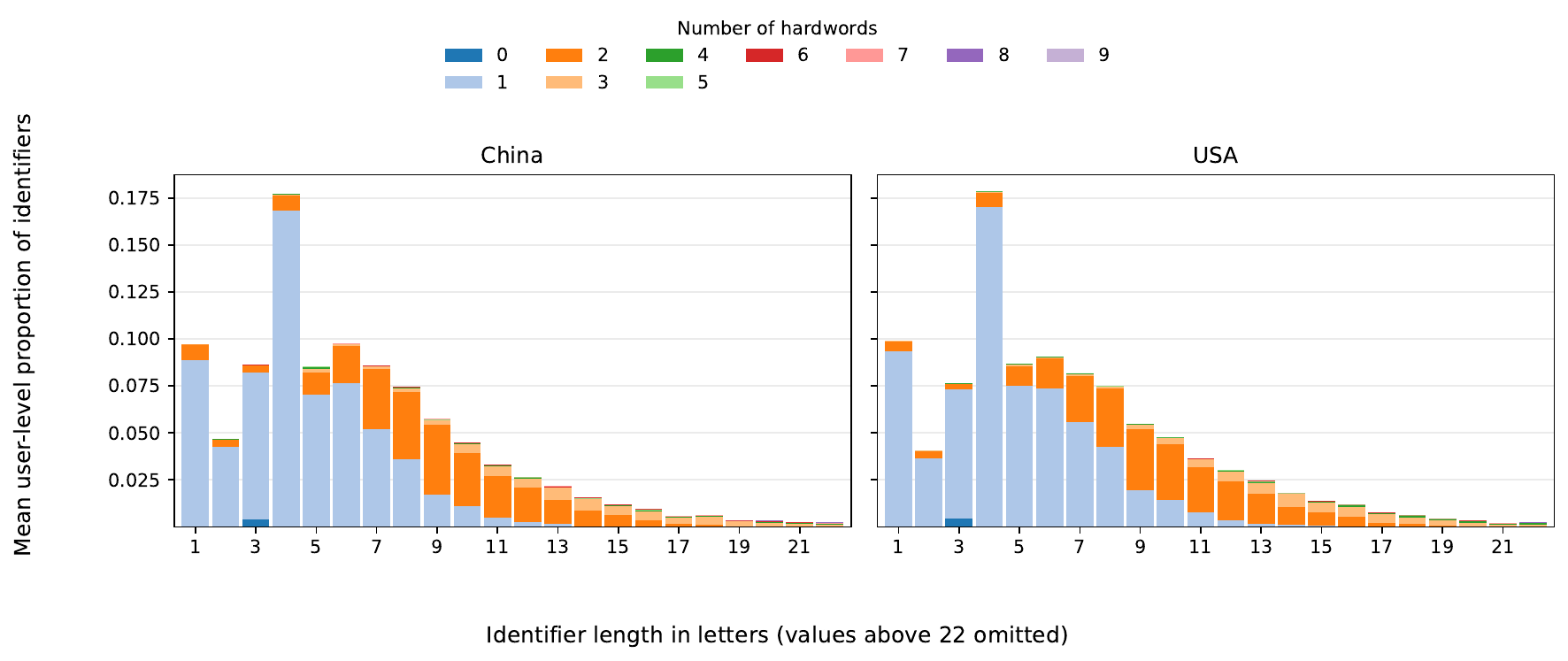}
    \caption{Comparison of identifier-length distributions by hardword count for Chinese and American developers. Identifier lengths above the common 99th-percentile cutoff are omitted.}
    \label{fig:length_letter_to_word_combined}
\end{figure}

Crucially, however, the conceptual complexity—defined by the number of hardwords per identifier—shows no statistical difference between the two groups ($p = 0.3014$). This implies that while the linguistic ``building blocks'' differ in length, the structural logic used to compose identifiers is cross-culturally consistent. As visualized in Figure \ref{fig:length_letter_to_word_combined}, both groups follow similar distributional patterns, suggesting that the observed difference lies primarily in lexical compactness rather than in the number of concepts combined per identifier.

\subsection{Morphological Characteristics}

\subsubsection{Theoretical Background and Motivation}
The quality and readability of an identifier are heavily influenced by its lexical composition—the types of building blocks used to construct it. This research seeks to compare the prevalence of these different units in the code of Chinese and American developers, focusing on the tension between descriptiveness and conciseness.

\textbf{Dictionary Words}\\
The use of semantically rich, full dictionary words is the foundation of descriptive naming. Identifier names that clearly convey a variable's purpose are widely encouraged in software engineering best practices, and research has consistently shown that using dictionary-based terms improves comprehension \cite{Corazza-Abbreviation, japanese-Java_scope, Lawrie-Codequality2007a}. Frameworks for systematically promoting descriptiveness often rely on these lexicon- and grammar-based components \cite{Caprile-ReconstructingIdentifier}.

\textbf{Abbreviations}\\
The cognitive impact of abbreviations in code is a subject of ongoing debate. While they serve the goal of conciseness, they often do so at the expense of clarity. Some studies report that abbreviations can reduce comprehension and maintainability \cite{Hofmeister-Abbreviation, Takang-Abbreviation}, while others find their impact is minimal, particularly when the terms are familiar to the development team or strictly domain-specific \cite{Lawrie-Abbreviation, Scanniello-Abbreviation, AlSuhaibani-ProfessionalDevNamingMethods}.

\textbf{Numbers and Lexical Noise}\\
The use of numbers in variable names is typically considered a form of lexical noise that detracts from identifier quality. Practices such as using sequential numeric suffixes (e.g., \texttt{comment\_1}, \texttt{comment\_2}) are often criticized for indicating a lack of meaningful differentiation between variables \cite{oop_naming_practices}. Similarly, typographical errors harm readability by increasing the cognitive load on the developer, who must mentally correct the word to understand its intent.

\subsubsection{GitHub Experiment}

\paragraph{Method}
Our analysis of identifier morphology began by classifying each constituent softword into mutually exclusive categories, primarily distinguishing between \textbf{dictionary words}, \textbf{abbreviations}, \textbf{numbers}, \textbf{typographical errors}, and \textbf{unidentifiable words}.

To assign each softword to a category, we employed a hierarchical classification pipeline. The process was executed in a specific order to handle simpler cases first and preserve the most ambiguous tokens for advanced analysis:
\begin{itemize}
    \item \textbf{Numerical Analysis:} Tokens were first processed using regular expressions to identify and label simple numerical tokens.
    \item \textbf{Dictionary Lookup:} We performed a lookup against a dictionary based on ENABLE (Enhanced North American Benchmark Lexicon). Any matching token was classified as a dictionary word.
    \item \textbf{Abbreviations and Typos:} Tokens that were not numbers or dictionary words were passed to a hybrid classifier utilizing a Large Language Model (LLM) to distinguish between intentional abbreviations (including acronyms and technical terms) and typographical errors.
    \item \textbf{Unidentifiable:} Any token not classified in the preceding steps was labeled as unidentifiable.
\end{itemize}

Following the labeling of every softword, we conducted a series of quantitative and qualitative analyses. We measured the proportion of identifiers in each dataset composed of dictionary words, abbreviations, typos, numbers, or unidentifiable terms. Finally, to move beyond aggregate statistics, we qualitatively compared the most frequent full identifiers, hardwords, and abbreviations from each cohort, and analyzed the natural frequency distribution of the vocabulary used.

\paragraph{Results}
Table~\ref{tab:morphological} presents a detailed comparison of the morphological characteristics of identifiers from the Chinese and American codebases. The analysis reveals a clear and consistent divergence in naming styles, primarily centered on a trade-off between conciseness and lexical formality.

\begin{table}[H]
\scriptsize
\centering
\setlength{\tabcolsep}{5pt}
\begin{tabular}{lcccccc}
\toprule
& \multicolumn{2}{c}{\textbf{USA}} 
& \multicolumn{2}{c}{\textbf{China}} 
& & \\
\textbf{Category} 
& \textbf{Sample Size} 
& \textbf{\%} 
& \textbf{Sample Size} 
& \textbf{\%} 
& \textbf{\% Change} 
& \textbf{p-value} \\
\midrule
Abbreviation Usage & 221{,}280 & 16.94\% & 185{,}562 & 19.85\% & 17.16 & <0.0001 \\
Only Contains Dictionary Words        & 221{,}280 & 63.75\% & 185{,}562 & 59.80\% & –6.19 & 0.0029 \\
Typo     & 221,280 & 0.18\% & 185,562 & 0.43\% & 142.89 & 0.0001 \\
Contains Number      & 221,280 & 2.58\% & 185,562 & 3.97\% & 54.21  & 0.0001 \\
Unidentifiable       & 221,280 & 0.31\% & 185,562 & 0.47\% & 51.06  & 0.0517 \\
\bottomrule
\end{tabular}
\caption{Morphological Difference in identifiers between USA and China.}
\label{tab:morphological}
\end{table}

The most significant findings indicate distinct strategies for achieving brevity. Chinese developers are more likely to utilize abbreviations, with a usage rate of 19.85\% compared to 16.94\% for American developers ($p < 0.0001$). This preference for conciseness is further reflected in a higher incidence of lexical ``noise'': identifiers from the Chinese cohort contain significantly more numbers (3.97\% vs. 2.58\%, $p < 0.0001$) and typographical errors (0.43\% vs. 0.18\%, $p < 0.0001$).

Conversely, American developers show a stronger preference for using identifiers composed exclusively of full English dictionary words (63.75\% vs. 59.80\%, $p = 0.0029$). This suggests a greater emphasis on semantic transparency and adherence to standard lexical forms over brevity.

Taken together, these results suggest that both groups build identifiers from the same fundamental components but use them in slightly different measures, reflecting a stylistic divergence between a clarity-focused strategy and a conciseness-focused strategy.

\begin{figure}[!htbp]
\centering
\includegraphics[width=0.8\textwidth]{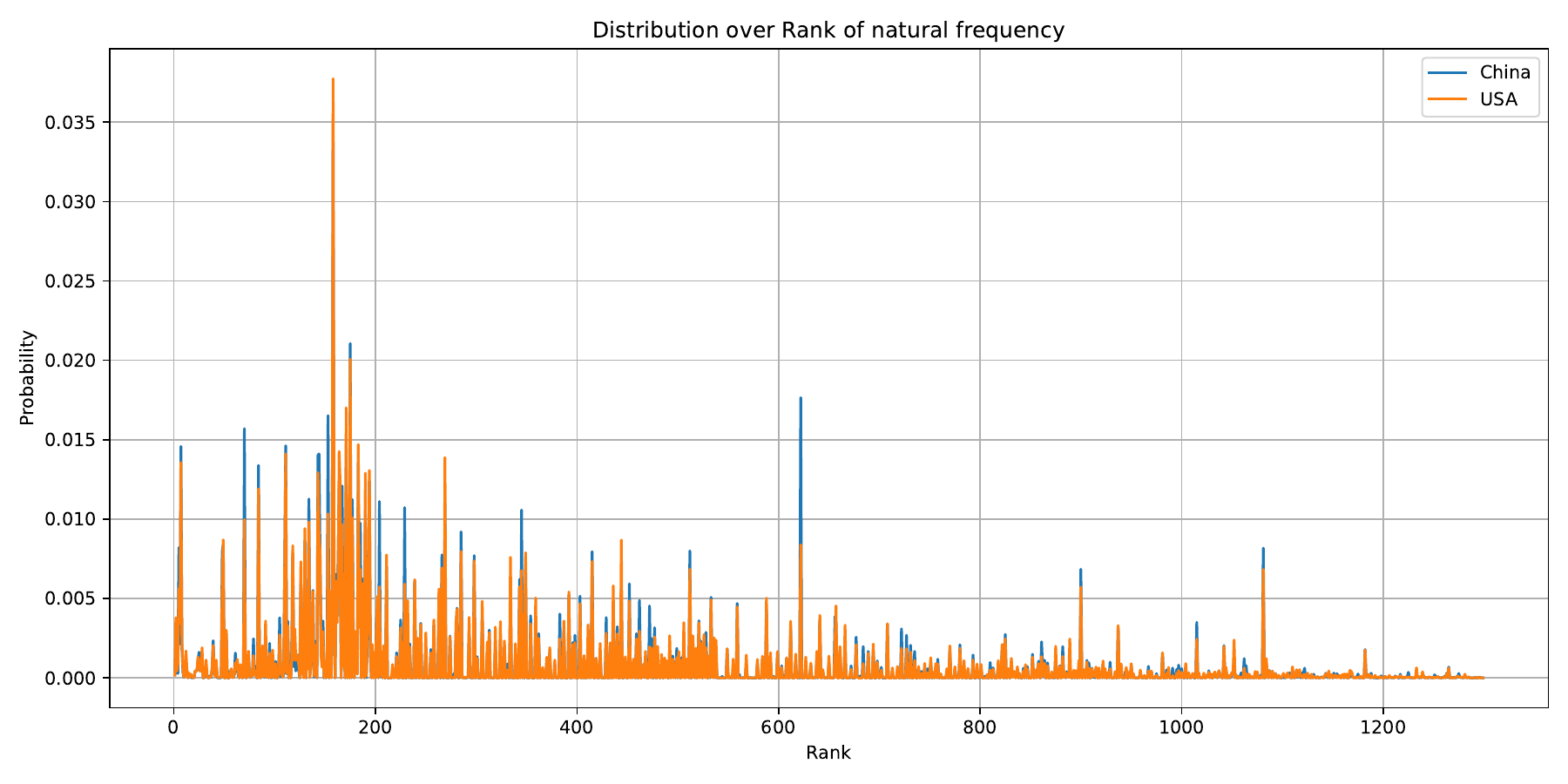}
\caption{Natural Frequency Rank Distribution}
\label{Figure:natural_frequency_rank_distribution}
\end{figure}

\paragraph{Divergent Vocabulary}
Word choice provides a complementary view of naming behavior beyond aggregate morphology. To situate identifier words relative to general English usage, Figure~\ref{Figure:natural_frequency_rank_distribution} plots the natural-language frequency rank of the softwords that appear in identifiers. The most common identifier words are not the most common words in English. Instead, both cohorts draw heavily from a mid-frequency region of English vocabulary: words that are common enough to be broadly recognizable, but more semantically informative than very high-frequency function words such as \textit{the}, \textit{of}, or \textit{is}.

This shared preference suggests that developers apply a similar implicit filter when turning English words into identifier components. Against this shared background, however, the two cohorts differ in which specific words they favor. Table~\ref{tab:word_freq} presents two directional rankings: the 40 softwords with the largest proportional frequency advantage in the Chinese cohort and the corresponding 40 for the American cohort. These are therefore the words with the largest relative differences between cohorts, not the 40 most frequently used words overall. Words absent from either cohort were excluded. The reported frequencies are user-balanced means: frequencies were first normalized within each developer and then averaged across developers in that cohort.

\begin{table}[htbp]
\centering
\caption{Softwords with the largest proportional frequency differences between cohorts}
\label{tab:word_freq}
\scriptsize
\setlength{\tabcolsep}{4pt}
\begin{tabular}{lrr@{\hspace{1em}}lrr}
\toprule
\multicolumn{3}{c}{\textbf{Relatively more frequent in China}} &
\multicolumn{3}{c}{\textbf{Relatively more frequent in USA}} \\
\cmidrule(lr){1-3} \cmidrule(lr){4-6}
\textbf{Word} & \textbf{China} & \textbf{USA} &
\textbf{Word} & \textbf{China} & \textbf{USA} \\
\midrule
slave      & 2.08e-04 & 5.16e-07 & subitem     & 7.63e-08 & 2.37e-04 \\
guid       & 2.46e-04 & 8.35e-07 & tabulate    & 7.63e-08 & 1.93e-04 \\
cypher     & 1.04e-04 & 3.68e-07 & bytestring  & 7.63e-08 & 1.10e-04 \\
stale      & 1.71e-04 & 7.10e-07 & sentinel    & 7.63e-08 & 1.07e-04 \\
ipa        & 1.26e-04 & 6.91e-07 & interpret   & 1.53e-07 & 1.94e-04 \\
anonymous  & 1.36e-04 & 8.35e-07 & alive       & 7.63e-08 & 9.55e-05 \\
bullets    & 1.22e-04 & 7.65e-07 & lc          & 7.63e-08 & 8.95e-05 \\
importer   & 1.64e-04 & 1.12e-06 & specific    & 7.63e-08 & 7.24e-05 \\
foot       & 3.39e-04 & 2.80e-06 & regular     & 7.63e-08 & 7.12e-05 \\
mongodb    & 3.95e-04 & 3.29e-06 & xz          & 7.63e-08 & 6.72e-05 \\
entrez     & 1.17e-04 & 1.10e-06 & nt          & 7.63e-08 & 5.95e-05 \\
chinese    & 2.85e-04 & 2.88e-06 & funcs       & 1.53e-07 & 1.10e-04 \\
far        & 3.63e-05 & 3.68e-07 & multiline   & 7.63e-08 & 5.41e-05 \\
ei         & 3.58e-05 & 3.68e-07 & assoc       & 7.63e-08 & 5.39e-05 \\
poses      & 9.40e-05 & 9.82e-07 & logged      & 7.63e-08 & 5.35e-05 \\
ips        & 6.74e-05 & 8.35e-07 & debugging   & 7.63e-08 & 5.19e-05 \\
inputbox   & 7.63e-05 & 9.82e-07 & artifact    & 7.63e-08 & 5.06e-05 \\
dw         & 6.79e-05 & 8.86e-07 & tok         & 7.63e-08 & 5.04e-05 \\
references & 1.77e-04 & 2.38e-06 & spawn       & 7.63e-08 & 4.71e-05 \\
security   & 1.15e-04 & 1.59e-06 & exported    & 7.63e-08 & 4.70e-05 \\
director   & 6.36e-05 & 8.85e-07 & remainder   & 7.63e-08 & 4.41e-05 \\
fw         & 1.23e-04 & 1.96e-06 & guesses     & 7.63e-08 & 4.12e-05 \\
coll       & 1.20e-04 & 1.92e-06 & inode       & 7.63e-08 & 4.10e-05 \\
autocommit & 4.66e-05 & 7.65e-07 & resolved    & 7.63e-08 & 3.90e-05 \\
weakref    & 6.24e-05 & 1.04e-06 & conditional & 7.63e-08 & 3.61e-05 \\
attention  & 1.58e-04 & 2.67e-06 & xlen        & 7.63e-08 & 3.58e-05 \\
divide     & 4.07e-05 & 6.91e-07 & defined     & 7.63e-08 & 3.55e-05 \\
cdata      & 4.11e-05 & 7.10e-07 & authstr     & 7.63e-08 & 3.50e-05 \\
vb         & 4.96e-04 & 8.83e-06 & unmatched   & 7.63e-08 & 3.37e-05 \\
bn         & 4.26e-04 & 7.61e-06 & realm       & 2.29e-07 & 9.30e-05 \\
singer     & 8.90e-05 & 1.59e-06 & failures    & 1.53e-07 & 6.02e-05 \\
suf        & 4.63e-05 & 8.32e-07 & controls    & 1.53e-07 & 6.01e-05 \\
purchase   & 5.03e-05 & 9.33e-07 & reading     & 7.63e-08 & 2.92e-05 \\
sorter     & 5.31e-05 & 9.86e-07 & libs        & 7.63e-08 & 2.64e-05 \\
baidu      & 5.85e-05 & 1.10e-06 & something   & 1.53e-07 & 5.23e-05 \\
mx         & 7.52e-05 & 1.42e-06 & arbitrary   & 1.53e-07 & 4.86e-05 \\
decay      & 2.01e-04 & 3.87e-06 & stripper    & 7.63e-08 & 2.35e-05 \\
picture    & 7.75e-05 & 1.51e-06 & met         & 7.63e-08 & 2.34e-05 \\
isotope    & 5.28e-05 & 1.03e-06 & delim       & 2.29e-07 & 6.32e-05 \\
hybrid     & 2.60e-05 & 5.16e-07 & metavar     & 7.63e-08 & 2.06e-05 \\
\bottomrule
\end{tabular}
\end{table}

Because proportional differences become large when the comparison frequency is very small, several extreme entries involve rare words. The table should therefore be read as a descriptive comparison of contrasting vocabulary, not as evidence that every listed word is common.

The two directional lists reveal three broad contrasts:
\begin{itemize}
    \item \textbf{Technical Jargon and Evolving Terminology:} The China-favored list includes technology- and platform-related terms such as \texttt{guid}, \texttt{mongodb}, \texttt{cypher}, and \texttt{autocommit}, whereas the USA-favored list includes more systems- and tooling-oriented terms such as \texttt{bytestring}, \texttt{sentinel}, \texttt{inode}, \texttt{spawn}, \texttt{delim}, and \texttt{metavar}. The China-favored list also contains \texttt{slave}, likely referring to the ``master/slave'' architectural pattern. Its relative prominence may reflect uneven adoption of newer terminology, although repository age and project domain are also plausible explanations.
    \item \textbf{Regionally-Specific Vocabulary:} The China-favored list contains a clear regional fingerprint in \texttt{baidu} and the relatively frequent use of \texttt{chinese}. The USA-favored list contains no comparable nationally specific brand or geographic marker, making this regional signal asymmetric in the sampled projects.
    \item \textbf{Descriptive General Vocabulary:} Ordinary English descriptors are especially visible in the USA-favored list, including \texttt{specific}, \texttt{regular}, \texttt{interpret}, \texttt{debugging}, \texttt{artifact}, \texttt{resolved}, \texttt{conditional}, and \texttt{defined}. This pattern is consistent with the morphological result that American developers more often construct identifiers entirely from dictionary words, while the China-favored list is more strongly characterized by stack-specific and regional vocabulary.
\end{itemize}

This vocabulary analysis suggests that while the structural strategies of naming (e.g., word selection based on frequency) are shared, the specific content is shaped by differing technical ecosystems, project domains, and cultural contexts.

\subsection{Zipfian Analysis and Lexical Economy}
\label{Review:NameLength}

\subsubsection{Theoretical Background and Motivation}
Prior research by Amit and Feitelson \cite{Dror-ZipfLaw} establishes a link between identifier length and natural language principles, specifically the ``Principle of Least Effort.'' This principle posits an inverse correlation between word length and usage frequency: the most frequently used terms in a language tend to be the shortest.

This phenomenon underpins Zipf's Law, a foundational model in quantitative linguistics predicting that the frequency of a word decays proportionally to its rank:
\[
f(r) = \frac{f(1)}{r}
\]
where $r$ is the rank of a word in a frequency table and $f(r)$ is its frequency. Studies have demonstrated that identifier frequency in software source code adheres to a Zipfian distribution \cite{Dror-ZipfLaw, Dror-Reanalysis}. This suggests that software naming—much like natural language—is governed by the competing pressures of repetition, regularity, and economy. Dorin and Montenegro framed this trade-off as ``Linguistic Economy,'' where developers must navigate the tension between conciseness (brevity) and clarity (descriptiveness) \cite{Dorin-LinguisticEconomy}.

\subsubsection{GitHub Experiment}

\paragraph{Methodology}
To assess conformity to Zipfian laws and lexical economy, we analyzed the relationship between identifier frequency and length. Length was measured in two dimensions: character count and ``hardword'' count (the number of constituent words within a \texttt{camelCase} or \texttt{snake\_case} identifier).

\begin{figure}[!htbp]
\centering
\includegraphics[width=0.8\textwidth]{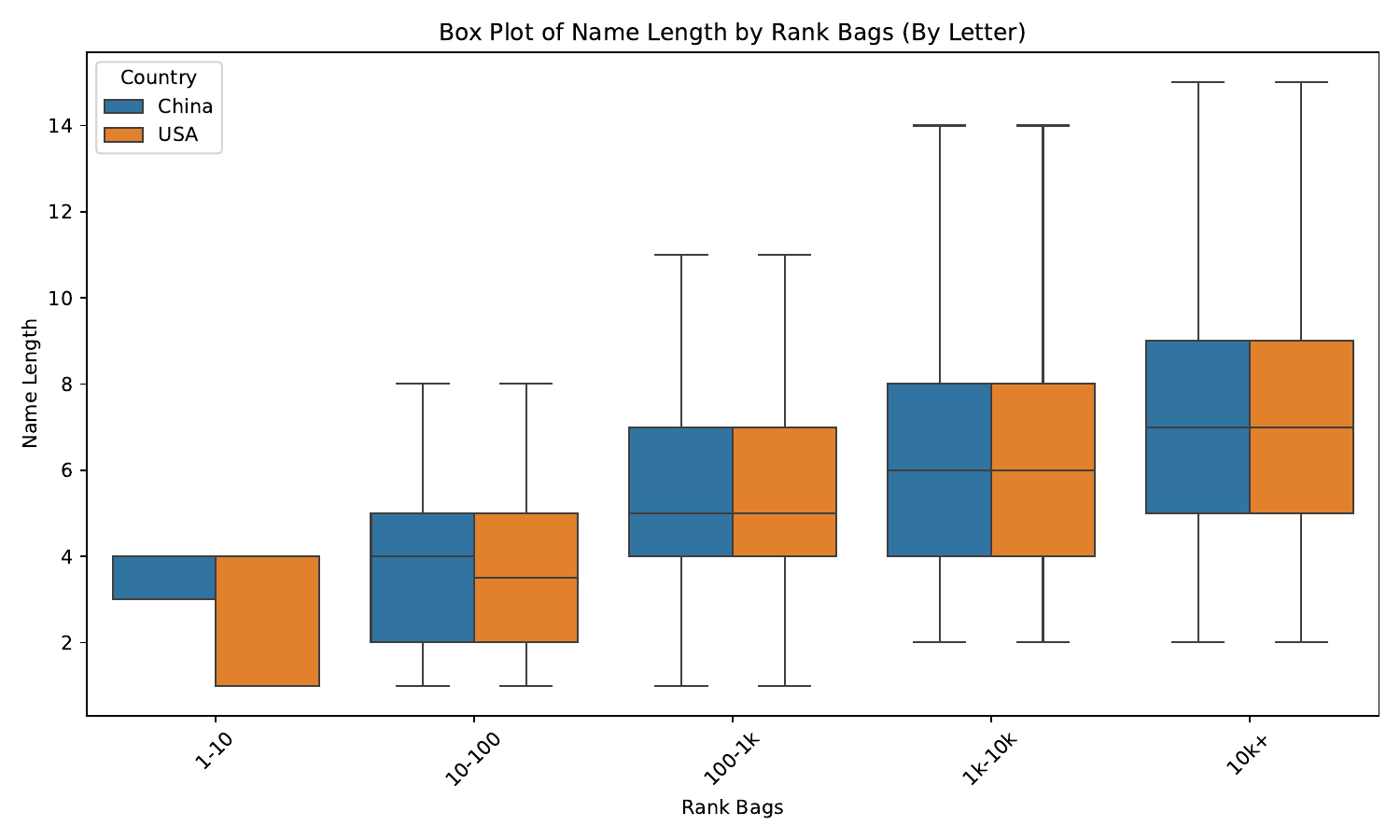}
\caption{Distribution of Average Identifier Length by Frequency Rank}
\label{Figure:length_to_frquency_bag}
\end{figure}

\paragraph{Results: Length vs. Frequency}
Figure~\ref{Figure:length_to_frquency_bag} illustrates the average character length of identifiers across logarithmically spaced frequency rank intervals.

The data in Figure~\ref{Figure:length_to_frquency_bag} validates the ``Principle of Least Effort'' across both demographics. As frequency decreases (moving left to right across rank bins), average identifier length increases. This confirms that both Chinese and American developers broadly adhere to Zipfian patterns, preferring shorter names for high-frequency concepts.

However, a divergence appears within the highest-frequency identifiers (top 10 rank bin). Chinese developers exhibit a tight clustering of lengths between three and four characters. In contrast, American developers show a wider dispersion, heavily utilizing identifiers between one and four characters.

This top-rank difference is consistent with the underlying lexical choices: in the top-10 rank bin, one-letter identifiers account for roughly one-third of the American data, compared with about one-fifth of the Chinese data. The American dataset therefore includes more one-letter variables (e.g., \texttt{i}, \texttt{x}, \texttt{n}) among its highest-ranked identifiers, while both groups share a reliance on four-letter words (e.g., \texttt{self}, \texttt{name}, \texttt{data}). As ranking decreases (bins 11-100), the distributions converge, though Chinese identifiers retain a marginally higher median length in this intermediate range.

\begin{figure}[!htbp]
\centering
\includegraphics[width=0.8\textwidth]{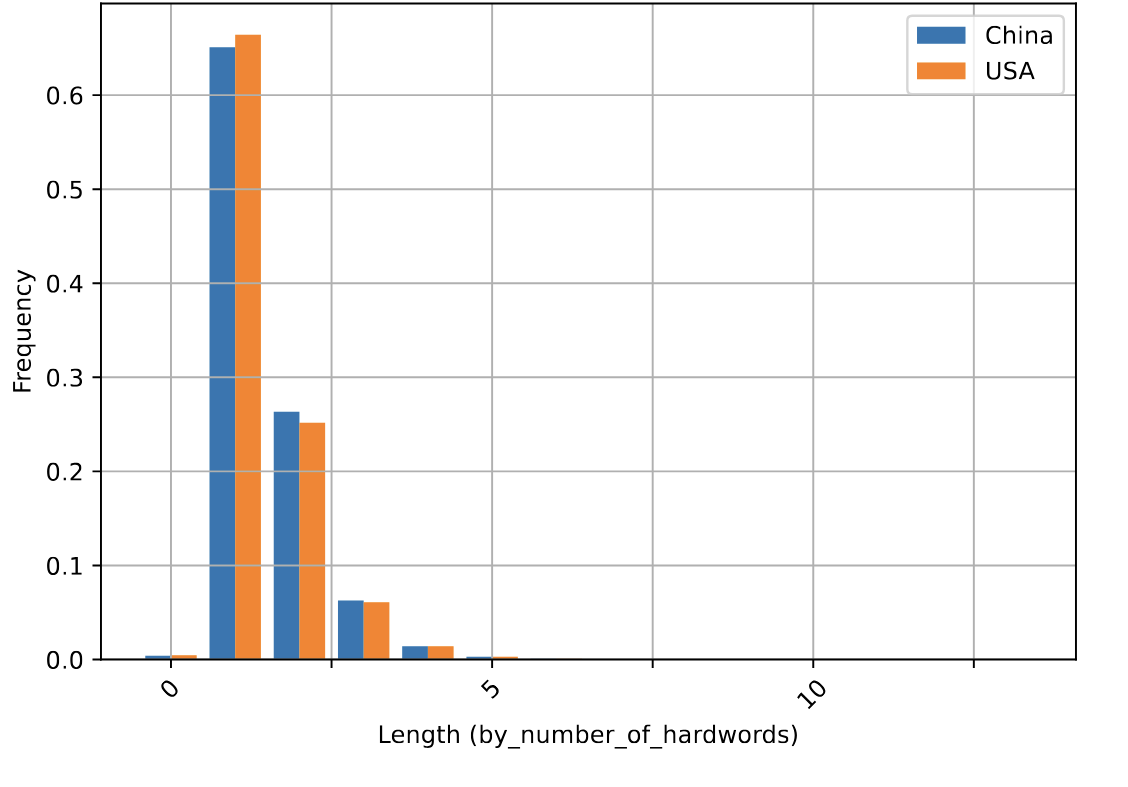}
\caption{Identifier Frequency by Number of Hardwords}
\label{Figure:length_to_frquency(by_number_of_hardwords)}
\end{figure}

\paragraph{Results: Hardword Analysis}
We further examined complexity by counting ``hardwords.''\footnote{Note: Symbols and numbers are excluded. Identifiers such as \textit{``\_\_2011\_\_"} are treated as having a hardword count and length of 0.} Figure~\ref{Figure:length_to_frquency(by_number_of_hardwords)} displays the probability distribution.

The probability distribution in Figure~\ref{Figure:length_to_frquency(by_number_of_hardwords)} suggests a similar overall complexity profile across the two groups. The differences are small: American developers show a slightly higher preference for single-hardword identifiers, whereas Chinese developers exhibit a slightly higher tendency toward two-hardword identifiers. The usage of identifiers containing three or more hardwords is negligible and uniform across both groups.

\begin{figure}[!htbp]
\centering
\includegraphics[width=0.8\textwidth]{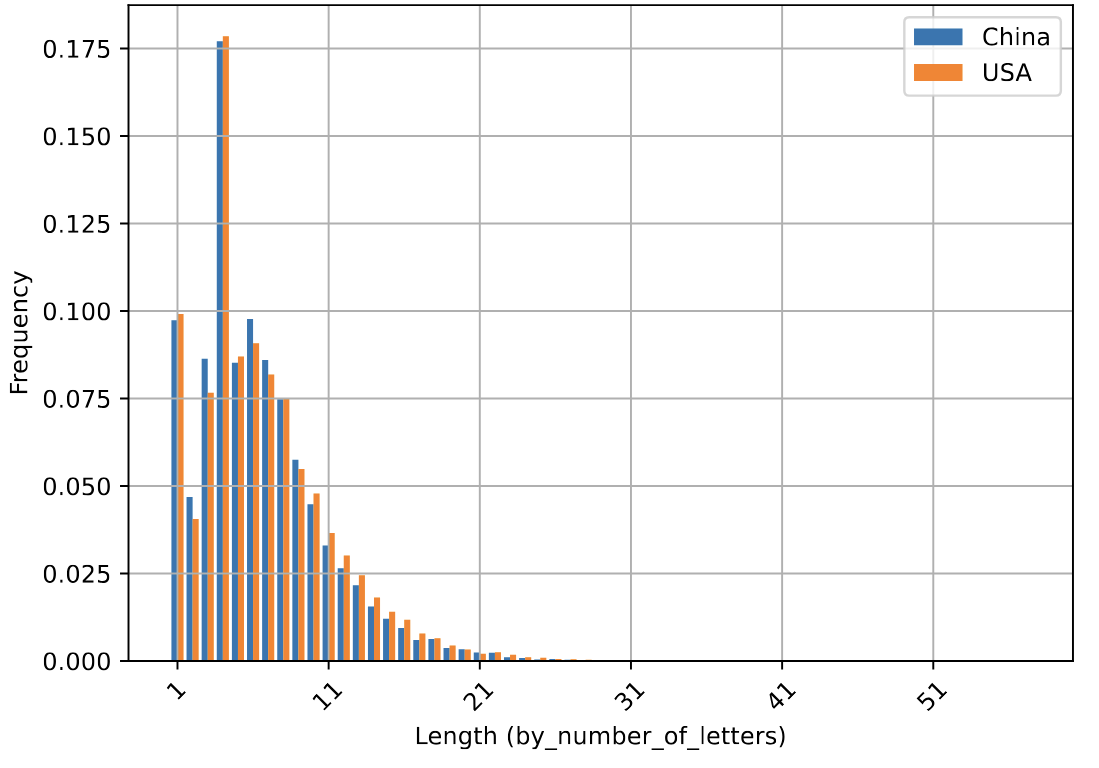}
\caption{Identifier Frequency by Character Count}
\label{Figure:length_to_frquency(by_number_of_letters)}
\end{figure}

\paragraph{Results: Character Count Analysis}
Figure~\ref{Figure:length_to_frquency(by_number_of_letters)} breaks down identifier frequency by specific character counts.

This figure highlights a modest difference in identifier length. Chinese developers use slightly more identifiers of two or three characters, while American developers use slightly more identifiers in the 10--20 character range, contributing to a somewhat heavier tail. This pattern suggests a small tendency toward more concise naming among Chinese developers and slightly longer naming among American developers, as observed previously in Table \ref{tab:zipf_length_metrics}.

\begin{figure}[!htbp]
\centering
\includegraphics[width=0.8\textwidth]{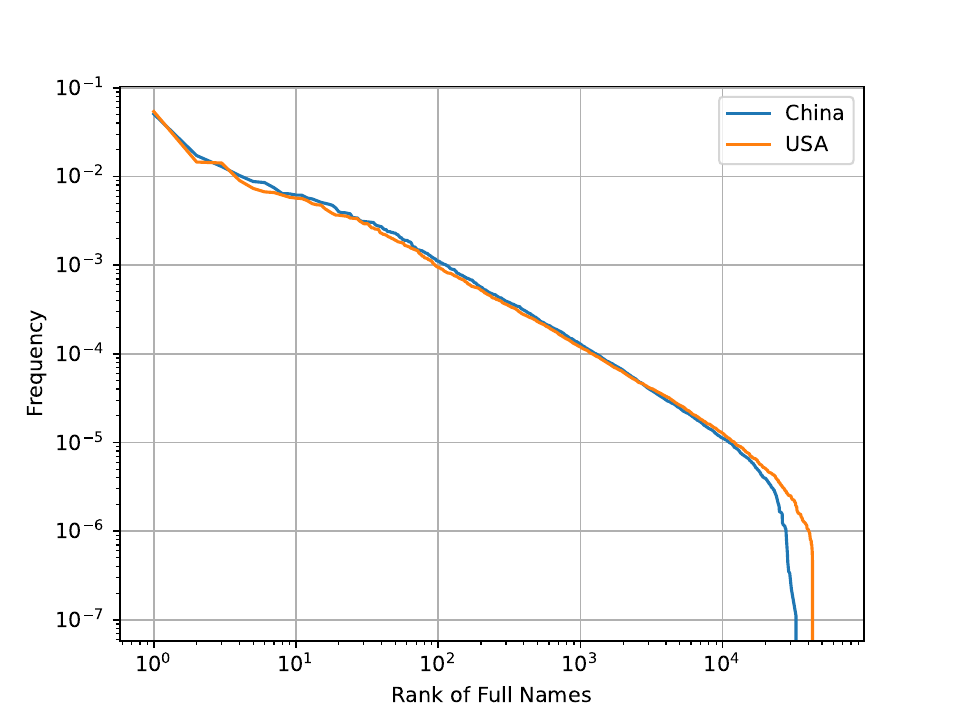}
\caption{Rank-Frequency Distribution (Full Identifiers)}
\label{Figure:Zipf_Graph}
\end{figure}

\paragraph{Results: Zipfian Distribution}
Finally, we examined the global distribution of identifier frequencies. Figure~\ref{Figure:Zipf_Graph} plots the rank-frequency distribution for full identifier names on a log-log scale.

Both datasets exhibit the linear downward slope characteristic of Zipf's Law, confirming that identifier usage in both populations follows the power-law distribution ubiquitous in natural languages. The remarkable alignment of the curves in the high-frequency domain (the head) underscores the universality of this principle in programming.

However, a divergence occurs in the ``long tail.'' The American distribution (orange) extends significantly further to the right than the Chinese distribution (blue). This indicates a richer vocabulary of unique, low-frequency identifiers among American developers. It suggests a tendency to create highly specific, context-dependent names rather than reusing a smaller set of generic identifiers.

\begin{figure}[!htbp]
\centering
\includegraphics[width=0.8\textwidth]{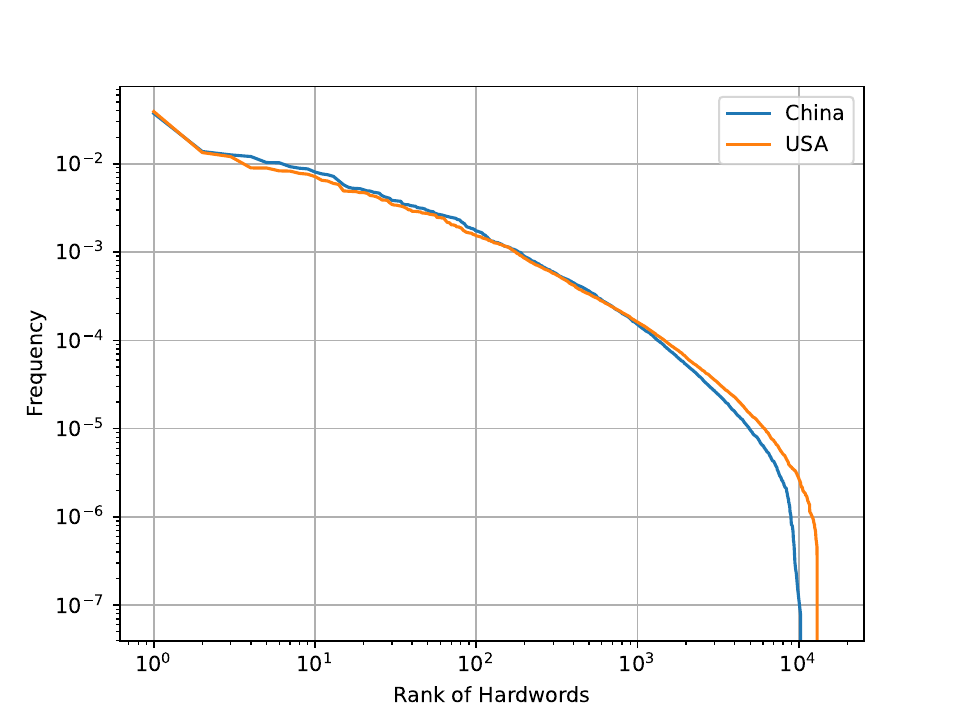}
\caption{Rank-Frequency Distribution (Constituent Hardwords)}
\label{Figure:Zipf_Graph_hardword}
\end{figure}

When analyzing constituent hardwords (Figure~\ref{Figure:Zipf_Graph_hardword}), the linear Zipfian relationship curves, indicating that semantic building blocks may not follow a simple power law. Consistent with the full-identifier analysis, the American data extends further into the tail. This implies a larger effective vocabulary among American developers. The Chinese dataset, while statistically similar in shape, is more concentrated. This aligns with our previous observations regarding the Chinese preference for abbreviations and shorter forms, which naturally constrains the pool of unique hardwords.

\section{Discussion and Conclusion}
\subsection{Summary of Findings and Interpretation}

This research investigated the extent to which the linguistic background of a developer systematically influences their identifier naming practices. The results reveal a nuanced reality: the influence of a developer's native language is both statistically significant and structurally real, yet it is not absolute. Rather than a simple deterministic relationship, naming practices emerge from a dynamic interplay between many factors.

\paragraph{Evidence of Linguistic Transfer}
The most compelling evidence for linguistic influence appears where programming constructs map closely to natural language grammatical patterns. In these instances, developers frequently—and likely unconsciously—transfer habits from their native tongue to their code.

The most pervasive pattern observed was \textbf{grammatical simplification}. Features that are mandatory in English but absent or optional in Mandarin were consistently underutilized by Chinese developers.
\begin{itemize}
    \item \textbf{Pluralization:} In survey experiments, Chinese speakers were significantly less likely to use plural nouns for collection types (e.g., a $-59.27\%$ difference in the social media scenario, $p<0.001$), mirroring Mandarin's lack of mandatory nominal plural marking.
    \item \textbf{Tense Marking:} The GitHub analysis revealed that Chinese developers used past-tense verbs ending in \texttt{-ed} far less frequently ($-35.34\%$, $p=0.0003$), aligning with the absence of morphological tense inflection in Mandarin.
    \item \textbf{Copula Omission:} The tendency to omit linking verbs (e.g., \texttt{cell\_flagged} vs. \texttt{is\_cell\_flagged}) was significantly higher among Chinese developers, reflecting Chinese syntactic structures where such copulas are often elided.
\end{itemize}

Beyond morphology, native-language syntax was also associated with word order in boolean identifiers. American respondents consistently favored interrogative, copula-first structures (e.g., \texttt{is\_screen\_off}), with 64--68\% selecting this pattern across the three scenarios. Chinese respondents selected the same pattern in only 27--35\% of cases and therefore more often favored the declarative, subject-before-copula structure (e.g., \texttt{screen\_is\_off}). The between-group differences were statistically significant in all three scenarios ($p < 0.0001$), a pattern consistent with the possibility that familiar question-formation structures influence identifier construction.

\paragraph{The Emergence of Stylistic ``Dialects"}
Beyond grammar, our analysis revealed consistent differences in lexical style, pointing to the existence of distinct naming ``dialects.'' The central divergence lies in the trade-off between \textbf{brevity and lexical formality}.
\begin{itemize}
    \item \textbf{Economy vs. Formality:} The Chinese developer codebase evinced a preference for conciseness, containing significantly more abbreviations ($+17.16\%$, $p < 0.0001$) and numbers ($+54.21\%$, $p < 0.0001$), with shorter constituent hardwords ($-4.55\%$, $p = 0.0010$). Conversely, American developers prioritized lexical formality, using full dictionary words significantly more often ($-6.19\%$, $p=0.0029$).
    \item \textbf{Vocabulary Selection:} While fundamental identifiers (e.g., \texttt{self}, \texttt{data}, \texttt{get}) remain ubiquitous across both groups, distinct lexical conventions emerge in the secondary vocabulary. The Zipfian analysis further shows that Chinese developers draw on a smaller effective vocabulary: their rank--frequency curves are more concentrated and truncate earlier in the long tail than the American curves. This indicates that while the ``grammar'' of code remains global, the semantic choices for domain-specific concepts diverge between the two populations.
\end{itemize}

These patterns suggest that while both groups adhere to global syntactic conventions, they operate with differing stylistic priorities, resulting in codebases with measurably different lexical textures. At the same time, the structural differences that do appear---such as hardword length and compositional complexity---are typically very small in absolute magnitude, even when statistically detectable.

\subsection{Future Work}

This paper establishes that native language influences naming practices; it would be interesting for future research to extend beyond lexical features to semantic, contextual, and generative dimensions.

It would be interesting to deepen the analysis to phrase-level grammatical adherence \cite{Butler-JavaNamingConvention, Binkley-POS} and semantic nuance, specifically the precision of near-synonyms \cite{Dror-HowDevChoseName}. Employing Large Language Models (LLMs) to measure identifier perplexity could help quantify the ``naturalness'' of names across groups. Linking this linguistic analysis to quality outcomes---for example, by scanning for Linguistic Antipatterns \cite{Arnaoudova-antipattern2015, Dror-Comprehension}---would clarify whether specific backgrounds correlate with more misleading names. Collaborative contexts would also be worth examining: the pressure to assimilate to project norms may mitigate the native-language effects observed in single-author environments \cite{Allamanis-onlyPaper, AlSuhaibani-ProfessionalDevNamingMethods}.

Finally, benchmarking Generative AI against these human cohorts would be a natural next step. It would be interesting to determine whether LLMs---trained on global, multilingual corpora---merely reflect a statistical average of international naming variance, or whether they synthesize a more standardized style that differs from either human cohort.
\subsection{Threats to Validity}

\paragraph{Internal and Construct Validity}
We acknowledge the risk of Type I errors given the volume of feature comparisons, though this was mitigated by relying on a priori hypotheses.

The GitHub analysis is also subject to potential confounds. Domain-specific technical vocabulary (e.g., \texttt{mongodb}) may cause lexical clustering to reflect technical specialization rather than purely linguistic preference. Developer experience was not measured for the GitHub cohort. Because prior research has shown that less experienced developers tend to use slightly shorter identifiers with slightly fewer concepts \cite{Dror-HowDevChoseName}, experience remains a possible unmeasured confound when interpreting the length-related findings.

The survey presents separate validity concerns. Responses may suffer from the lack of professional context (``top-of-mind'' answers), and despite mitigation efforts, English prompts may still introduce accessibility bias for non-native speakers~\cite{Dror-HowDevChoseName}.

A further construct-validity concern is that open-ended naming responses sometimes reflected divergent interpretations of the task itself—different functional goals, inverted Boolean polarity (e.g., \texttt{isFlagged} vs.\ \texttt{canRevealCell}), or differing architectural assumptions (e.g., \texttt{fetch} vs.\ \texttt{get})—rather than alternative labels for a shared concept. We did not systematically compare these interpretive strategies across the Chinese and American cohorts, so we treat them as a source of within-cohort noise rather than as a cross-linguistic finding.

\paragraph{External Validity and Generalizability}
Biases inherent to GitHub (e.g., self-reported locations, verifiable emails) may skew the sample toward established developers. Furthermore, findings specific to Python's dynamic typing may not generalize to statically typed idioms (e.g., C++). The GitHub corpus consists of frozen repository snapshots collected in December 2024. Because the corpus was not filtered by commit date or AI-assistance status, it cannot establish a strictly pre-AI baseline. Whether LLM-based assistants reduce cross-linguistic variation in identifier naming remains an important question for future longitudinal analysis.

\subsection{Conclusion}

This article demonstrates that source code is not a sterile, universal medium, but a tapestry woven with the threads of human linguistic and cultural background. By quantifying how a developer's native language shapes their naming practices, we establish that software development is a fundamentally communicative act rooted in cognitive habit.

The insights provided here suggest a future where development tools, education, and workflows are culturally aware rather than culturally blind. As software engineering becomes an increasingly global endeavor, understanding the diverse ways we name our concepts—both real and virtual—is essential for fostering seamless collaboration. This research offers the empirical foundation necessary to build that future, moving us toward software that is not only functional but deeply human.

\section*{Acknowledgments}

The authors thank Dalia E. Spira for proposing the initial idea for this study and for her valuable contributions throughout the development of this paper.

\section*{Data and Code Availability}

Privacy-transformed, analysis-ready data, analysis notebooks, and supporting code for this study are openly available on Zenodo at \url{https://doi.org/10.5281/zenodo.22817275}. Raw participant records and repository-linkage information are excluded from the public release to protect privacy.

\printbibliography
\end{document}